\documentclass[sigconf,nonacm]{acmart}

\usepackage{tikz}
\usepackage{enumitem}
\usepackage{url}
\usetikzlibrary{positioning, arrows.meta}
\usepackage[noEnd=true]{algpseudocodex}
\usetikzlibrary{shapes.geometric}

\AtBeginDocument{%
  }

\newtheorem{theorem}{Theorem}[section]

\newtheorem{proposition}[theorem]{Proposition}
\newtheorem{corollary}[theorem]{Corollary}

\newcommand{\Neutral}{\textsc{Neutral}}
\newcommand{\AutoApp}{\textsc{AutoApp}}
\newcommand{\AutoDeny}{\textsc{AutoDeny}}

\theoremstyle{definition}

\theoremstyle{remark}
\newtheorem{remark}{Remark}[section]

\begin{document}

\title{Remembering Who to Trust: A Human-in-the-Loop File Access Approval System with an Adaptive Trust Model for Linux}

\author{Sanchana Arun}
\affiliation{%
  \institution{Department of Computer Science \& Engineering \\ Indian Institute of Technology Bombay}
  \city{Powai, Mumbai-400076}
  \country{India}}
\email{sanchanaarun21@gmail.com}

\author{Rushikesh K. Joshi}
\affiliation{%
  \institution{Department of Computer Science \& Engineering \\ Indian Institute of Technology Bombay}
  \city{Powai, Mumbai-400076}
  \country{India}}
\email{rkj@cse.iitb.ac.in}

\begin{abstract}
 Most modern approaches towards Linux file access security try to take the human out of the loop. They load a policy and then never think about it again. This kind of static policy mechanism is efficient but also has its own weaknesses. In this paper, we ask what happens if, for a set of highly sensitive files, access requires approval from the administrator. The idea that we develop in this paper is that {\em repeated human approval progressively build trust, whereas repeated human disapproval lowers it, requiring subsequent manual approvals to rebuild trust}. In our model, an \texttt{open()} request on a protected file passes through a role based pre-filter, after which the calling process waits until an administrator either approves or denies it. Further, the model incorporates a learning mode, wherein, repeated manual approvals earn a window of automatic approval and repeated manual denials earn a window of automatic denial. These windows grow with continued trust or distrust up to defined upper bounds. The paper presents a systematic formulation and a prototype implementation of this model in the Linux 6.1 LTS kernel. The performance of the base model is compared against that of the learning model to show how {\em approval fatigue} drops as trust develops over time, and the prototype is evaluated to validate the formulation, bounds, and runtime overhead.
\end{abstract}




\maketitle

\section{Introduction}
Most Linux file access control systems implement static policies that are not effective when it comes to flexible dynamic runtime needs. They tend to completely remove the human from the loop. Static policies are efficient to enforce at runtime because decisions are fixed in advance and it never has to look into the changing dynamics. However, rigidity is also a weakness, since such a policy cannot adapt to runtime exceptions or changing access needs \cite{oss}.

Our work is motivated by a sequence of questions. {\bf (RQ1)} First, can we build an adaptive file open security system based on human approvals? {\bf (RQ2)} Second, how can a set of highly sensitive files, like a file that contains your passwords, be protected so that they cannot be accessed without an administrator approval? {\bf (RQ3)} \textit\textit{Approval fatigue} is typically caused by repeated manual decision making; third, how can an approval mechanism be designed to reduce approval fatigue for administrators?

\paragraph{Our idea in brief.}
Instead of having a static policy, we involve the administrator in the decision and let the system remember the outcomes. When the administrator repeatedly approves a user's access to a sensitive file, the system learns to trust that user for that file and stops asking for a while. When the administrator repeatedly refuses, the system learns to distrust the user and refuses automatically for a while. These periods of automatic decisions grow as the same decision is repeated, but they are always bounded. Trust is therefore never permanent, and it can be withdrawn as readily as it is earned.

\paragraph{The prototype.} Our design has one main requirement: the process calling \texttt{open()} must sleep for up to 5 minutes, or until the administrator decides. To do this, we evaluate three options for our implementation:

\begin{itemize}[leftmargin=*, itemindent=0pt]

\item \textbf{Extended Berkeley Packet Filter (eBPF) \cite{kernel_bpf_docs}.} Sleepable BPF programs (\path{BPF_F_SLEEPABLE}) exist in Linux 6.1 \cite{sleepable_bpf}. However, a BPF program cannot sleep on a kernel wait queue while waiting for a human action \cite{kernel_bpf_docs}, so eBPF does not meet our requirement.

\item \textbf{Loadable Kernel Modules (LKM) \cite{lkm}.} An LKM would avoid recompiling the kernel. However, \path{do_sys_openat2()}, the function in \texttt{fs/open.c} we want to hook, is not exported to loadable modules \cite{export_symbol,kernel_open}. We would therefore have to rely on kprobes or ftrace \cite{kprobes,ftrace}, and calling a sleep function from either can crash the kernel \cite{kprobes,sleepdocs,lkm}. LKMs are therefore not suitable for our prototype.

\item \textbf{Linux Security Module (LSM) \cite{lsm_docs}.} Using LSM hooks for this mechanism is the long term goal. However, the LSM \path{file_open} hook sits deep in the VFS and also runs for files opened by the kernel itself \cite{lsm_docs}. Putting processes to sleep there for several minutes requires careful handling to avoid freezing the system \cite{locking_docs}. We therefore leave this option for future work.

\end{itemize}

In summary, eBPF and LKM cannot meet our requirement, and LSM can only do so with careful handling of long sleeps. We therefore implement our design as a kernel patch to \path{do_sys_openat2()}, which is a funtion in \path{fs/open.c} through which \texttt{open()} requests from user space are handled. This lets us test our design in a clean and isolated setting before moving to LSM.

\paragraph{What the prototype does not cover.}
Our prototype only intercepts file opens that pass through \path{do_sys_openat2()}. Other open paths, such as \path{io_uring}, \path{open_by_handle_at()}, \path{execve()}, and internal kernel opens, are not checked. Files opened before the monitor starts and file descriptors passed over UNIX domain sockets are also not tracked. Moving to an LSM hook \cite{lsm_docs} in future work can address several of these paths.

\subsubsection*{\textbf{Contributions:}}
\begin{itemize}
    \item Design of a role--domain pre-filter paired with a per-(user, file) state machine using bounded, geometrically growing auto-approval and auto-denial windows.

    \item A working prototype hooking \path{do_sys_openat2()} in \path{fs/open.c} on Linux 6.1 LTS.

    \item A formal analysis comparing the base and learning models, deriving bounds on manual decisions and showing that approval fatigue drops over time.

    \item Empirical evaluations validating our analytical bounds, testing security safeguards and attack exposure, and measuring syscall latency overhead.
\end{itemize}

\paragraph{Paper organization.}
Section~\ref{sec:relatedworks} reviews related work and states how our approach differs. Section~\ref{sec:terminology} explains the terminologies and notations used in the rest of this paper. Section~\ref{sec:threat} presents the threat model and goals. Section~\ref{sec:design} describes the design flow, and Section~\ref{sec:designdetail} explains the individual design choices and the implementation. Section~\ref{sec:formal_analysis} gives the formal analysis of approval fatigue, Section~\ref{sec:evaluations} evaluates the prototype, and Sections~\ref{sec:limitations} discuss limitations and Section~\ref{sec:conclusion} concludes the paper along with a discussion of future work.

\section{Related Works}\label{sec:relatedworks}

We review existing security mechanisms that handle file access control security, along with their core features and suitability from the point of view of the proposed approach.

\textbf{Policy-based access control.} REMUS~\cite{remus} is a kernel reference monitor that checks system calls such as \texttt{open} and \texttt{execve} against an in-kernel Access Control Database, which prevents even a compromised root daemon from modifying protected files. SELinux~\cite{selinux,selinux2,selinux3} enforces label-based mandatory access control, combining Type Enforcement and Role Based Access Control. AppArmor~\cite{apparmor} confines specific programs with pathname-based profiles. \texttt{fapolicyd}~\cite{fapolicyd} uses the \textit{fanotify} API to let a user-space daemon allow or deny file access and execution based on trust databases and rules. All of these decide from pre-configured rules. A request outside the policy is denied, and an administrator must edit the policy to change that. None of them can pause a request and ask a human at runtime.

\textbf{System call filtering.} Confine~\cite{confine} and Jesse~\cite{jesse} generate a \texttt{seccomp} profile that blocks every system call a program is not expected to need. Confine combines a brief container-launch monitoring phase with static analysis, while Jesse relies on static analysis of compiled ELF binaries alone. Once active, the profile does not adapt to runtime behavior, and a call that the analysis missed is rejected by the kernel, which can cause the application to fail.

\textbf{Runtime mediation and learning-based approaches.} Failsafe~\cite{dlp,dlpthesis} is a Linux data loss prevention prototype that hooks \path{do_sys_openat2()} and other file system calls through \texttt{ftrace} and consults a user-space client. If the client does not answer within 5 seconds, it allows the operation to avoid deadlock, and its decisions come from pre-configured JSON rules. TOMOYO Linux~\cite{tomoyo} builds a per-process execution history and allows or blocks file access based on it. Its policy is frozen once the administrator leaves the learning phase, and a missed legitimate access is rejected and logged, so the administrator must update the rules later manually.

\paragraph{\textbf{Our Approach.}} From the above analysis of prior art, we identify two main issues with current file access security policies:
\begin{enumerate}
    \item Static rules are too rigid to handle changing runtime needs.

    \item Fully interactive policies may cause approval fatigue, since the administrator must decide on every file open request.
\end{enumerate}
For highly sensitive files, we want the flexibility of a human decision. An administrator can account for the context behind each access request. The challenge is to obtain that judgment without exhausting the administrator. Therefore, we developed an approach to keep the human in the loop and let the system learn from the decisions the human makes.

The following sections explains the terminologies used in this paper, formalizes the threat model, and system design.

\begin{table*}[t]
\centering
\caption{Notation used in the design sections.}
\label{tab:notation}
\begin{tabular}{@{}l p{0.70\columnwidth}@{}}
\toprule
\textbf{Symbol} & \textbf{Meaning} \\
\midrule
$R_1,\dots,R_6$ & Roles (classes of users) \\
$D_1,\dots,D_8$ & Domains (classes of files) \\
\Neutral, \AutoApp, \AutoDeny & The three trust states of a (user, file) pair \\
$m,\ n$ & Consecutive manual approvals / denials needed to enter \AutoApp{} / \AutoDeny{} \\
$T_0,\ D_0$ & Length of the first approval / denial trust window \\
$w,\ z$ & Growth factors of successive approval / denial windows \\
$T_{\max},\ D_{\max}$ & Caps on approval / denial window lengths \\
\bottomrule
\end{tabular}
\end{table*}

\section{Terminologies and Notations} \label{sec:terminology}

This section introduces the terms and symbols (Table~\ref{tab:notation}) used in the rest of the paper. The functions of each part is explained in later sections.

\subsubsection*{\textbf{Users, Files and Requests}}
The \emph{administrator} is the human who holds final authority over the sensitive files. A \emph{protected file} is a file the administrator has listed as highly sensitive in the \emph{protected-file list}, which is a plain text file \path{(/etc/security/f_list.txt)}. The protected files are written one in each line into this text file. A \emph{user} is an account, identified by its user ID. An \emph{open request} is an \texttt{open()} call by a user's process on a protected file. Opens on all other files are never mediated.

A $(\mathit{user},\mathit{file})$ \emph{pair} is one particular user with one particular protected file. Trust is earned and lost per pair. For example, Alice's history with one file says nothing about her access to another file, or about Bob's access to the same file.

\subsubsection*{\textbf{Registering Protected Files}}
The kernel recognises a protected file not by its path but by its \emph{identity triple}: its inode number together with the major and minor numbers of the device holding it. This triple stays valid when the file is renamed, moved, or reached through a symlink, unlike a file path which can change. The \emph{registration daemon} is a user-space program that reads the protected-file list, finds each file's identity triple, assigns a unique integer \emph{file ID} (a small integer ($1, 2, \dots$) that the administrator later uses to name the file when answering requests) and a \emph{domain ID} (defined next) to each file and sends it to the kernel. The kernel stores all of this in the \emph{protected-file table}, which is an in-memory hash table. Looking a file up in this table tells the kernel whether the file is protected.

\subsubsection*{\textbf{Roles, Domains and the Pre-filter}}
Before the administrator is involved, a static check discards clearly illegitimate requests. A \emph{role} classifies a user by privilege and function, such as a web-server account, a regular user, or root. Each user has exactly one of six roles, $R_1,\dots,R_6$ (Table~\ref{tab:roles}). A \emph{domain} classifies a protected file by its path prefix and purpose, such as web content or system configuration. Each protected file belongs to exactly one of eight domains, $D_1,\dots,D_8$ (Table~\ref{tab:domains}), and its \emph{domain ID} is the index of its domain.

The \emph{role--domain access matrix} (Table~\ref{tab:accessmatrix}) holds a $0$ or $1$ for every (role, domain) combination. Looking up the requester's role and the file's domain in it is the \emph{pre-filter}: a $0$ refuses the request at once, and a $1$ passes it on to for administrator decision.

\subsubsection*{\textbf{Decisions}}
The administrator answers to all file access requests through the file \path{/proc/file_open_approval} we call the \emph{approval interface}. Reading the file lists the pending requests, and writing \texttt{yes <file ID> <user ID>} or \texttt{no <file ID> <user ID>} approves or disapproves a request.

Such a yes or no is a \emph{manual decision}. A \emph{manual approval} lets the open proceed, and a \emph{manual denial} makes it fail with a permission error. An \emph{automatic decision} is an answer given without prompting the administrator, which is possible only inside a trust window (defined below). A pending request can also end in a \emph{timeout} (no answer within 5 minutes) or a \emph{signal interruption}.

\subsubsection*{\textbf{Trust States and Windows}}
The system's memory is a small state machine (Figure~\ref{fig:userstate}) kept for each pair. A pair is always in one of three states:
\begin{itemize}
  \item \Neutral{}: no standing opinion. This is initial state of every pair. A request goes through the pre-filter and if it passes, goes to the administrator.
  \item \AutoApp{} (\emph{auto-approved}): requests by the pair are approved automatically.
  \item \AutoDeny{} (\emph{auto-denied}): requests by the pair are refused automatically with a permission error.
\end{itemize}
A pair moves from \Neutral{} to \AutoApp{} after $m$ consecutive manual approvals, and to \AutoDeny{} after $n$ consecutive manual denials. ``Consecutive'' means with no manual decision of the opposite kind in between. A manual decision of the opposite kind \emph{resets} the pair: the streak is discarded and the window length of the other kind returns to $T_0$. For example, if the administrator approves a pair twice and then denies it once, the two approvals are forgotten and the pair needs $m$ fresh approvals in a row to reach \AutoApp{}. The same holds in reverse for denials and $n$. We call $m$ and $n$ the \emph{auto-approval} and \emph{auto-denial thresholds}, and both are $3$ in our prototype.

The pair stays in \AutoApp{} or \AutoDeny{} only for a bounded \emph{trust window} (an \emph{approval window} or a \emph{denial window}). After it ends, the pair returns to \Neutral{} and must earn trust again. The first \AutoApp{} window lasts $T_0$ seconds and the first \AutoDeny{} window lasts $D_0$ seconds. Each further window of the same kind is longer by a constant factor, $w>1$ for approvals and $z>1$ for denials, so the lengths are $T_0,\ wT_0,\ w^2T_0,\dots$, a \emph{geometric progression} (same for denials with $z$ and $D_0$). Growth stops at the \emph{caps} $T_{\max}$ (approval) and $D_{\max}$ (denial), so neither trust nor distrust is ever permanent.

\subsubsection*{\textbf{Base and Learning Models}}
The \emph{base model} is the fully interactive baseline in which the administrator decides every request that passes the pre-filter. The \emph{learning model} is our proposal, in which trust windows let the system answer some requests automatically. \emph{Approval fatigue} is the burden of repeated manual decisions, measured by how many decisions the administrator has to make.

\section{Threat Model and Goals}\label{sec:threat}
We assume the attacker is an unprivileged user who tries to access the protected files or tamper with the mechanism itself. Root compromise is out of scope, since a fully compromised root account can bypass the mechanism (Section~\ref{sec:limitations}).

The system is designed around two properties:
\begin{enumerate}
    \item \textbf{Mediation of protected files:} Every open request on a protected file must be seen by a human, or be covered by an active trust window, before it succeeds. In our prototype, this covers all opens routed through \path{do_sys_openat2()}.

    \item \textbf{Growing and decaying trust:} Repeated manual approvals of a $(user, file)$ pair earn a bounded, \textit{growing} window of automatic approval. Likewise, repeated denials earn a bounded, growing window of automatic refusal.
\end{enumerate}

\section{Design Overview}\label{sec:design}
This section follows a
single request from the moment a process calls \texttt{open()} to the
moment it is admitted, refused, or put to sleep.

\paragraph{\textbf{The protected files setup}}
The administrator
writes the absolute paths of the sensitive files into the
protected-file list, and the registration daemon resolves each path to
its file identity, assigns a file ID and checks the file's domain using path prefixes and assigns the domain ID, and sends the
tuple \emph{(inode, major, minor, file ID, domain ID)} for each protected file to the kernel where the kernel stores it in an in-memory hash with $O(1)$ lookup. 

The registration daemon runs at boot and again whenever the list changes, which is monitored using \texttt{inotify} (a Linux kernel API that notifies user-space applications of filesystem events). It also runs again whenever a listed file changes, also monitored using \texttt{inotify}. This is to safeguard against cases where the inode of a file changes. For instance, when text editors like Vim perform atomic saves, which replaces the original file and assign it a new inode. If the table is not updated, the file would fall out of protection.
In this case the daemon registers the new inode and carries the approval
state of the old one forward.
%q
\paragraph{\textbf{Handling a request.}}
When a process calls \texttt{open()}, the call reaches \path{do_sys_openat2()}, where we have our modification. It checks the file's identity against the protected-file table and then proceeds as follows.

\vspace{2pt}
\small
\begin{algorithmic}
\If{file identity \textbf{not in} protected-file table}
  \State continue the standard open path \Comment{only cost: one $O(1)$ lookup}
\Else \Comment{this is an open request}
  \State $s \gets$ state of the $(\mathit{user},\mathit{file})$ pair
  \If{$s = $ \AutoApp{}}
    \State open the file \Comment{pre-filter and admin skipped}
  \ElsIf{$s = $ \AutoDeny{}}
    \State \Return permission error \Comment{admin not involved}
  \Else \Comment{$s = $ \Neutral{}: go through the pre-filter}
    \State $r \gets$ role ID of the user \Comment{Table~\ref{tab:roles}}
    \State $d \gets$ domain ID of the file \Comment{sent by the daemon}
    \If{access matrix entry for $(r, d)$ is $0$} \Comment{Table~\ref{tab:accessmatrix}}
      \State \Return permission error
    \Else \Comment{entry is $1$: human decision needed}
      \State put the process to sleep on a kernel wait queue
      \State request becomes \emph{pending} in \path{/proc/file_open_approval}
      \State wait for the first of: a decision, the 5-minute timeout, a signal
      \If{administrator wrote \texttt{yes <file ID> <user ID>}}
        \State open the file \Comment{manual approval}
      \ElsIf{administrator wrote \texttt{no <file ID> <user ID>}}
        \State \Return permission error \Comment{manual denial}
      \ElsIf{timeout expired}
        \State \Return timeout error
      \Else \Comment{a signal woke the process}
        \State \Return interrupt error
      \EndIf
    \EndIf
  \EndIf
\EndIf
\end{algorithmic}
\normalsize
\vspace{2pt}

Every access request on a protected file is therefore either decided by
the administrator, decided by an active trust window, or refused by the
pre-filter.

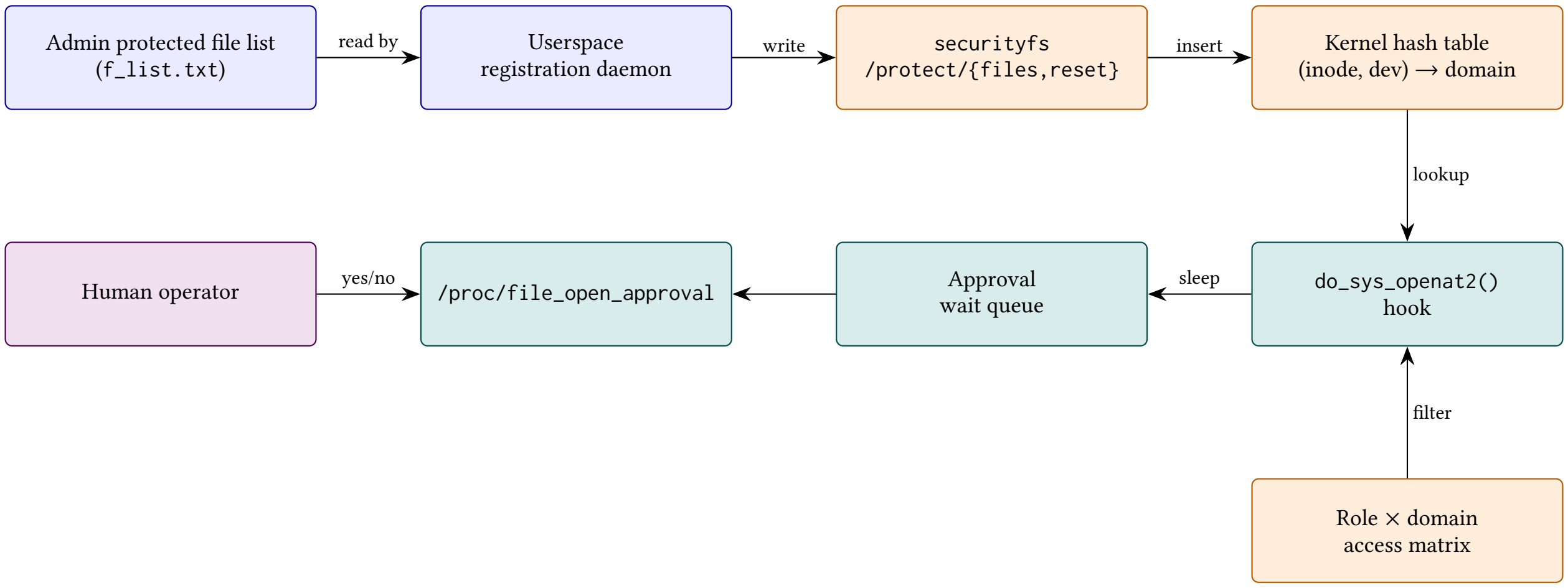
\begin{figure*}[t]\label{Fig:sysarch}
\centering
\begin{tikzpicture}[
  >={Stealth[length=2mm]},
  node distance=11mm and 11mm,
  blk/.style={draw, rounded corners=2pt, minimum height=11mm,
              minimum width=33mm, align=center, font=\footnotesize,
              inner sep=3pt},
  user/.style={blk, fill=blue!8,   draw=blue!60!black},
  kdata/.style={blk, fill=orange!14, draw=orange!70!black},
  kpath/.style={blk, fill=teal!15, draw=teal!60!black},
  human/.style={blk, fill=violet!12, draw=violet!60!black},
  lbl/.style={font=\scriptsize, inner sep=1.5pt}
]
% row 1: registration path
\node[user]  (list)   {Admin protected file list\\(\texttt{f\_list.txt})};
\node[user,  right=of list]   (daemon) {Userspace\\registration daemon};
\node[kdata, right=of daemon] (secfs)  {\texttt{securityfs}\\\texttt{/protect/\{files,reset\}}};
\node[kdata, right=of secfs]  (hash)   {Kernel hash table\\(inode, dev) $\to$ domain};
 
% row 2: open() path and approval interface
\node[kpath, below=14mm of hash]  (hook)  {\texttt{do\_sys\_openat2()}\\hook};
\node[kpath, left=of hook]        (queue) {Approval\\wait queue};
\node[kpath, left=of queue]       (proc)  {\texttt{/proc/file\_open\_approval}};
\node[human, left=of proc]        (human) {Human operator};
 
% row 3: access matrix
\node[kdata, below=14mm of hook]  (matrix) {Role $\times$ domain\\access matrix};
 
% registration edges
\draw[->] (list)   -- node[lbl, above] {read by} (daemon);
\draw[->] (daemon) -- node[lbl, above] {write} (secfs);
\draw[->] (secfs)  -- node[lbl, above] {insert} (hash);
 
% open() edges
\draw[->] (hash)   -- node[lbl, right] {lookup} (hook);
\draw[->] (matrix) -- node[lbl, right] {filter} (hook);
\draw[->] (hook)   -- node[lbl, above] {sleep} (queue);
\draw[->] (queue) -- (proc);
\draw[<-] (proc)  -- node[lbl, above] {yes/no} (human);
\end{tikzpicture}
\caption{System architecture. A userspace daemon registers the admin's
protected files into a kernel hash table via \texttt{securityfs}
(top row). The \texttt{open()} hook looks up the table and a static
role/domain matrix, then puts surviving requests to sleep on a wait
queue until a human operator decides through \texttt{/proc} (bottom
row). Blue: userspace; orange: kernel state; green: request path;
purple: human.}
\Description{Block diagram. Top row, left to right: admin file list,
userspace registration daemon, securityfs interface, kernel hash table.
The hash table feeds the open hook below it, which also receives a role
by domain access matrix. The hook feeds an approval wait queue, connected
to the /proc approval file and a human operator, who replies yes or no.}
\label{fig:architecture}
\end{figure*}

\section{System Architecture and Implementation}\label{sec:designdetail}
The implementation has two parts that meet at the protected-file table (Figure~\ref{fig:architecture}): a registration path that fills the table in kernel, and a runtime path that reads it. Resolving paths and symlinks is done in user space at registration time.

The rest of this section covers, in order: the daemon's pipeline from list to kernel, the role and domain model behind the pre-filter, the per-pair trust state machine, the sleeping and approval workflow, how reloads preserve learned state and the prototype's safeguards, and finally a worked example.

\subsection{Userspace daemon and information pipeline}

The registration daemon (\path{/usr/local/bin/fm_updater}, written in C) runs once at boot, and again whenever the protected-file list \path{/etc/security/f_list.txt} or a file listed in it changes, monitored using \texttt{inotify}. In each run it processes the list line by line:

\begin{enumerate}
    \item \textbf{Resolve.} It opens the path with \texttt{O\_PATH | O\_CLOEXEC}, which resolves symlinks without actually opening the file.
    
    \item \textbf{Identify.} It calls \texttt{fstat()}, which is system call that returns a file's metadata, on the resulting descriptor and extracts the inode number and the major and minor device numbers.
    
    \item \textbf{Label.} It assigns a unique file ID, which stays the same across incremental updates (Section~\ref{sec:fmstate}), and a domain ID obtained by matching the path prefix against the domain prefixes (Section~\ref{subsec:domainroles}).
    
    \item \textbf{Register.} It writes the tuple \emph{(inode, major, minor, file ID, domain ID)} to the kernel via the \texttt{securityfs} interface (\path{/sys/kernel/security/protect/files}). The kernel loads it into the protected-file table, an in-memory hash table built in the kernel with the \path{<linux/hashtable.h>} API and defined via \texttt{DEFINE\_HASHTABLE} macro, which gives $O(1)$ average case lookup. Table~\ref{tab:in-memory-hash} shows sample entries.
\end{enumerate}

\begin{table}[H]
    \caption{Sample entries in the in-kernel protected file table}
    \label{tab:in-memory-hash}
    \centering
    \begin{tabular}{lllll}
        \toprule
        \multicolumn{3}{c}{Lookup Identity} & \multicolumn{2}{c}{Metadata} \\
        \cmidrule(lr){1-3} \cmidrule(lr){4-5}
        Inode & Major & Minor & File ID & Domain ID \\
        \midrule
        131074 & 8 & 1 & 1 & 3 ($D_3$) \\
        524290 & 8 & 2 & 2 & 4 ($D_4$) \\
        786435 & 8 & 1 & 3 & 8 ($D_8$) \\
        \bottomrule
    \end{tabular}
\end{table}

\subsection{Domains and Roles}\label{subsec:domainroles}
Every user is mapped into a role, based on their functions and privilege level in the system (shown in Table~\ref{tab:roles}). The users were classified into 6 roles based on two things: their privilege level and what kind of service they run. 

On the privilege side, we separate root \texttt{fsuid == 0}, administrative users who belong to the \texttt{sudo} group or hold \texttt{CAP\_SYS\_ADMIN}, regular users ($\texttt{fsuid} \ge 1000$) and non-interactive system accounts $\texttt{(0 < fsuid < 1000)}$. On the service side, we separate services like Web and Database out of system daemons.

\begin{table}[h]
    \caption{Classification of Linux users into roles}
    \label{tab:roles}
    \begin{tabular}{lll}
        \toprule
        Roles & Types of users & Kernel Identification Criteria \\
        \midrule
         $R_1$ & Daemons & $0 < \text{fsuid} < 1000$ (non-Web/DB) \\
         $R_2$ & Web & $\text{fsuid == 33}$ (www-data) \\
         $R_3$ & Database & Configured DB service UIDs\\
         $R_4$ & Regular users & $\text{fsuid} \ge 1000$ (unprivileged)   \\
         $R_5$ & Admin & \texttt{sudo} or \texttt{CAP\_SYS\_ADMIN} \\
         $R_6$ & Root & $\text{fsuid} == 0$ \\
         \bottomrule
    \end{tabular}
\end{table}

\begin{table}
    \caption{Classification of Linux files into domains}
    \label{tab:domains}
    \footnotesize
    \centering
    \begin{tabular}{ll p{3cm}}
         \toprule
         Domains & Types of files & Paths   \\
         \midrule
         $D_1$ & Web & \texttt{/var/www}, 
                       \texttt{/srv} \newline
                       \texttt{/var/cache/nginx} \newline
                       \texttt{/var/cache/apache2}   \\
        \addlinespace[2pt]
         $D_2$ & Database storage & \texttt{/var/lib/mysql}                                     \newline
                                    \texttt{/var/lib/postgresql} \newline
                                    \texttt{/var/lib/redis} \newline
                                    \texttt{/var/lib/mongodb}   \\
         \addlinespace[2pt]
         $D_3$ & System configuration & \texttt{/etc}, 
                                        \texttt{/var/backups}    \\
         \addlinespace[2pt]
         $D_4$ & User home & \texttt{/home}, \texttt{/root} \newline
                                             \texttt{/tmp},\texttt{/var/tmp} \newline
                                             \texttt{/mnt}, \texttt{/media}   \\
         \addlinespace[2pt]
         $D_5$ & System executables & \texttt{/bin},
                                      \texttt{/sbin},
                                      \texttt{/usr/bin} \newline
                                      \texttt{/lib},
                                      \texttt{/usr/sbin}, \newline
                                      \texttt{/usr/lib},
                                      \texttt{/opt} \newline
                                      \texttt{/boot},
                                      \texttt{/usr/local}   \\
         \addlinespace[2pt]
         $D_6$ & System logs & \texttt{/var/log}, \texttt{/run} \newline
                                                  \texttt{/var/run}, 
                                                  \texttt{/var/spool}   \\
         \addlinespace[2pt]
         $D_7$ & Kernel Development & \texttt{/dev},
                                     \texttt{/proc},
                                     \texttt{/sys}  \\
         \addlinespace[2pt]
         $D_8$ & Meta (The protector files) & \texttt{/etc/security/} \newline
                                              \texttt{f\_list.txt} \newline
                                              \texttt{/sys/kernel/security/} \newline
                                              \texttt{protect} \newline
                                              \texttt{/usr/local/bin/} \newline
                                              \texttt{fm\_updater}   \\
        \bottomrule
    \end{tabular}
\end{table}

Similarly, files (objects) in the filesystem are grouped into 8 domains based on their directory prefixes, as detailed in Table~\ref{tab:domains}. To group protected files into the eight domains, we organized directories around two rules:
\begin{enumerate}
    \item \textbf{Functional and sensitivity grouping: }Directories are grouped by what they do and how much damage an unauthorized access would cause. This gives us application data ($D_1$ for web content and $D_2$ for database storage), system configuration ($D_3$), user and temporary storage ($D_4$), system executables and libraries ($D_5$), logs and runtime state ($D_6$), and kernel/device pseudo-filesystems ($D_7$).

    \item \textbf{Self-protection isolation ($D_8$):} Our own protector files including \path{f_list.txt}, the daemon and its \texttt{securityfs} interface, form their own domain. Isolating them into $D_8$ makes sure no non-admin role can tamper with the monitor itself.
\end{enumerate}

\paragraph{Assigning a domain.}
The daemon assigns a domain from the file's \emph{canonical} path and not from the path the administrator wrote so that we resolve all symlinks. To obtain the canonical path, it first opens the admin written path with the flags \texttt{O\_PATH | O\_CLOEXEC}. 

\texttt{O\_PATH} resolves any symlinks and returns a file descriptor for the underlying file without opening it for reading or writing. \texttt{O\_CLOEXEC} is to prevent the current daemon process from passing on the file descriptor of the previous file to its child processes. The daemon then calls \texttt{readlink()} on \path{/proc/self/fd/<fd>} (where \texttt{<fd>} is the resulting file descriptor) to obtain the canonical path on disk and matches it against the domain prefixes of Table~\ref{tab:domains} using \texttt{path\_has\_prefix()}, a function that checks whether a path begins with a given directory prefix. Because the more specific $D_8$ paths lie under the prefixes of other domains (for example, \path{/etc/security/f_list.txt} lies under \path{/etc}), $D_8$ is checked first.

Using the canonical path prevents a symlink from spoofing a domain. Suppose a web-server account ($R_2$) is allowed to access $D_1$ but not $D_3$, and the administrator protects \path{/var/www/app.conf}, which is a symlink to \path{/etc/app.conf}. Classifying the path as written would give $D_1$, so the request would pass the pre-filter and reach the administrator even though a web-server role has no business with system configuration. Classifying the canonical path gives $D_3$, so the pre-filter refuses the request.

\begin{table} [H]
    \caption{Role-domain access matrix}
    \label{tab:accessmatrix}
    \centering
    \begin{tabular}{c|cccccccc}
        \toprule
          & $D_1$ & $D_2$ & $D_3$ & $D_4$ & $D_5$ & $D_6$ & $D_7$ & $D_8$ \\
          \midrule
          $R_1$ & 0 & 0 & 1 & 0 & 1 & 1 & 1 & 0 \\
          $R_2$ & 1 & 0 & 0 & 0 & 1 & 1 & 0 & 0 \\
          $R_3$ & 0 & 1 & 0 & 0 & 1 & 1 & 0 & 0 \\
          $R_4$ & 1 & 1 & 1 & 1 & 1 & 1 & 1 & 0 \\
          $R_5$ & 1 & 1 & 1 & 1 & 1 & 1 & 1 & 1 \\
          $R_6$ & 1 & 1 & 1 & 1 & 1 & 1 & 1 & 1 \\
          
    \end{tabular}
    
\end{table}

Using these classifications, we define the Role-Domain Access Matrix as shown in Table~\ref{tab:accessmatrix}.  We build it around three main rules. First,  a 0 is assigned where the access clearly crosses a hard boundary. Second, any \texttt{(role, domain)} pair that could plausibly have a legitimate operational or administrative need is assigned a \texttt{1} which allows requests in the \texttt{Neutral} state to proceed for the human approval. Third, this matrix sits on top of standard Linux DAC, not replacing it. Our hook only runs on requests that have already passed normal kernel file permission checks and matched an inode in \texttt{f\_list.txt}, so a 1 in the matrix never grants a user access to a file that default Linux permissions would have blocked anyway.

The matrix is intentionally kept lenient in our prototype (meaning, there are way more number of $1$s than there are $0$s) so that there is no accidental  enforcement of a rigid static policy. It is only intended to be a sanity check to block clearly unauthorized access so that the admin is not bothered for the decision making.

\subsection{User states}
\begin{figure}[H]
    \centering
    \resizebox{\columnwidth}{!}{
        \begin{tikzpicture}[
          state/.style={draw, circle, minimum size=1.8cm, align=center, font=\small},
          arr/.style={-{Stealth[length=2mm]}, thick},
          every node/.style={font=\scriptsize}
        ]
    
        \node[state, fill=gray!10] (neutral) {Neutral};
        \node[state, fill=green!15, right=4.2cm of neutral] (approved) {Auto-\\approved};
        \node[state, fill=red!15, below=3.2cm of neutral] (denied) {Auto-\\denied};
    
        \draw[arr] (neutral) to[bend left=18] node[above, align=center]{$m$ consecutive approvals \\ Next \AutoApp{} time window: \\ \textbf{min($w^jT_0$, $T_\text{max}$)} \\ } (approved);
        \draw[arr] (approved) to[bend left=18] node[below, align=center]{window expires} (neutral);
        \draw[arr] (neutral) to[bend right=18] node[left, align=right]{$n$ consecutive\\denials \\ Next \AutoDeny{} \\ time window: \\  \textbf{min($z^jD_0$, $D_\text{max}$)}} (denied);
        \draw[arr] (denied) to[bend right=18] node[right, align=left]{window expires} (neutral);
            
        \end{tikzpicture}
    }
    \caption{State diagram for each $(\text{user}, \text{file})$ pair.}
    \label{fig:userstate}
\end{figure}
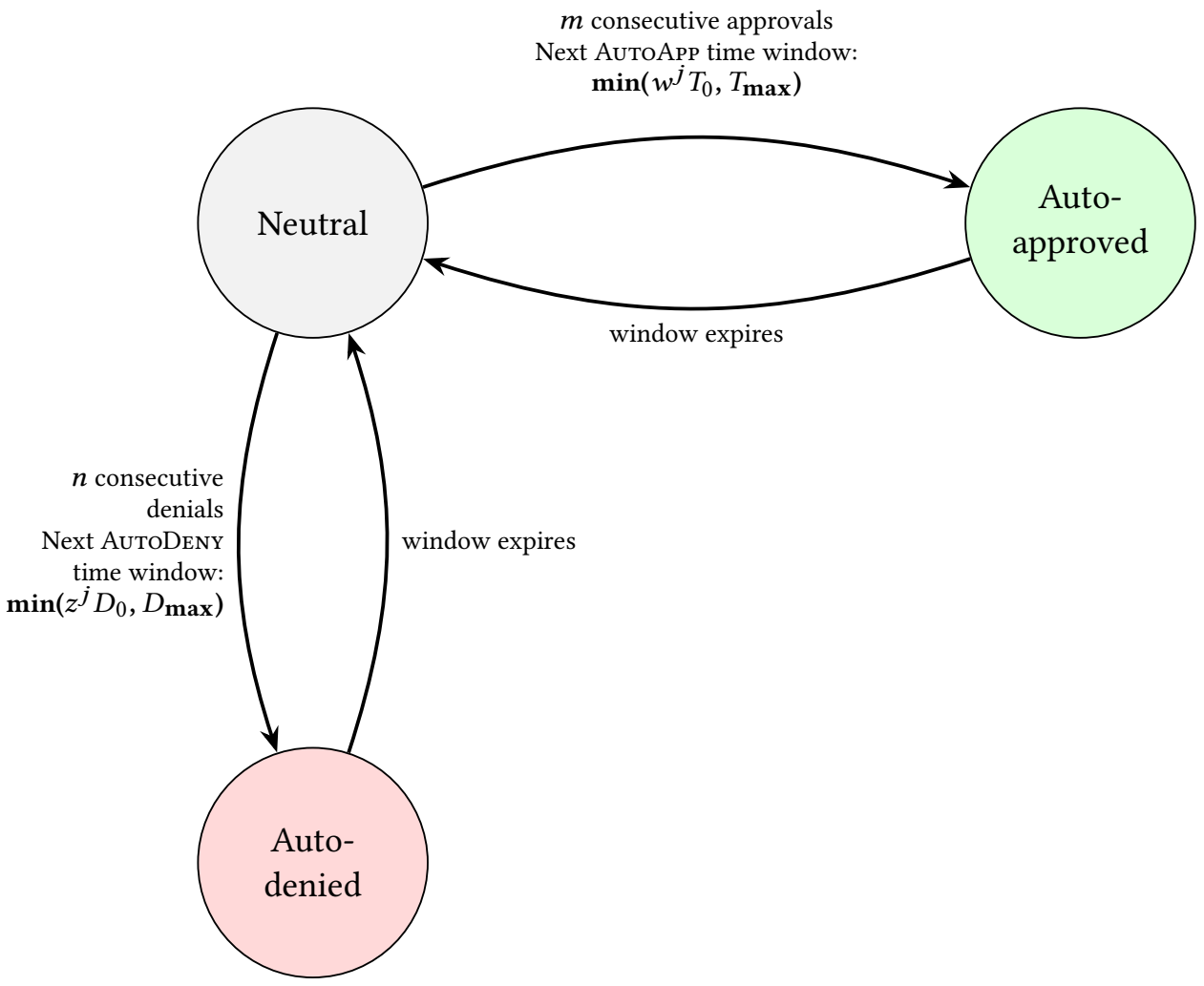

To prevent approval fatigue, the kernel maintains an internal state machine for every $(user, file)$ pair. Each pair transitions between three states: \Neutral{}, \AutoApp{} and \AutoDeny{}.
The state transitions for a $(\text{user}, \text{file})$ pair are shown in Figure~\ref{fig:userstate}.

Here, $j \ge 0$ indexes the current trust-window escalation cycle for the
$(\text{user}, \text{file})$ pair (starting at $0$ and resetting on an opposing
manual decision).

\paragraph{What is stored.}
For each pair the kernel keeps its current state and three values: the approval streak $a$, the denial streak $d$ (the number of consecutive manual approvals and denials so far), and the escalation cycle counter $j$ (the number of consecutive windows earned since the last reset). Every pair starts in \Neutral{} with $a = d = j = 0$. In our prototype $D_0 = T_0$.

\paragraph{How events change it.}
Only a pair in \Neutral{} produces manual decisions, because the other two states answer requests by themselves. The rules are:
\begin{itemize}
    \item \textbf{Manual approval.} The approval streak grows ($a \leftarrow a+1$), and any prior denial history is reset ($d \leftarrow 0$, and $j \leftarrow 0$ if the previous decision or window was a denial). If $a = m$, the pair enters \AutoApp{} for $\min(w^j T_0,\, T_{\max})$ seconds, after which $j \leftarrow j+1$ and $a \leftarrow 0$.
    \item \textbf{Manual denial.} The denial streak grows ($d \leftarrow d+1$), and any prior approval history is reset ($a \leftarrow 0$, and $j \leftarrow 0$ if the previous decision or window was an approval). If $d = n$, the pair enters \AutoDeny{} for $\min(z^j D_0,\, D_{\max})$ seconds, after which $j \leftarrow j+1$ and $d \leftarrow 0$.
    \item \textbf{Window expiry.} The pair returns to \Neutral{} with $a = d = 0$. The counter $j$ is \emph{kept}, which is what makes the next window longer.
    \item \textbf{Timeout or interruption.} Nothing changes, since none of these is a manual decision.
\end{itemize}

\paragraph{Window lengths.}
A pair that has already earned $j$ windows of one kind (approval or disapproval) since its last reset gets its next window of that kind with length $\min(w^jT_0,\,T_{\max})$ for approvals, or $\min(z^jD_0,\,D_{\max})$ for denials, so the first window has $j=0$.

The value $j$ is reset with a decision of the opposite kind. So a pair with an uninterrupted history of approvals earns ever longer windows, while a single denial returns it to the shortest one.

In our current prototype, the parameters $m$, $n$, $T_0$, $w$, $z$, $T_{\max}$ and $D_{\max}$ are hardcoded constants in the kernel. We measure all window durations using the Linux kernel's \texttt{ktime\_get()} API. In future, these parameters can be exposed so administrators so that they can tune them dynamically at runtime.

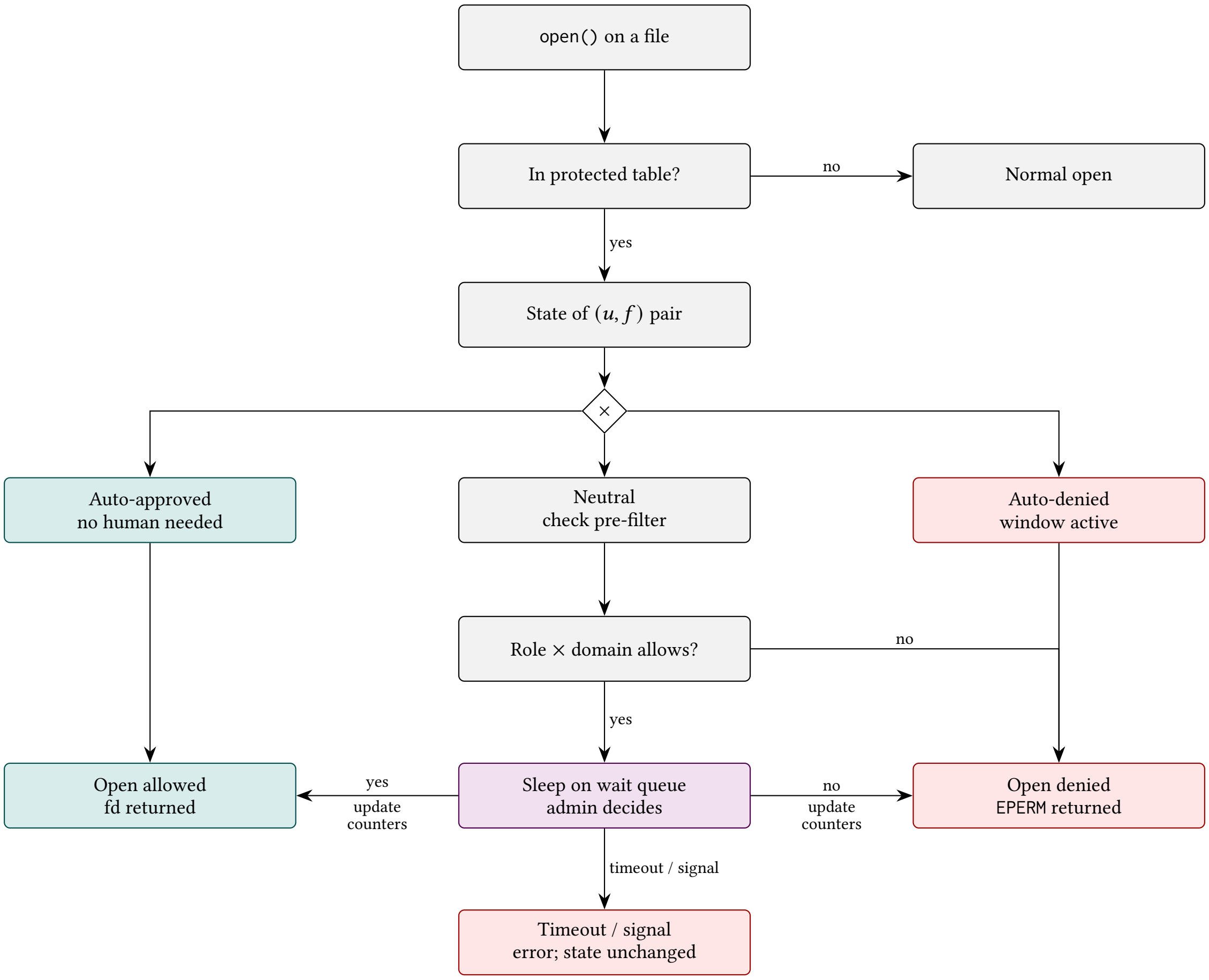
\begin{figure*}[t]
\centering
\begin{tikzpicture}[
  >={Stealth[length=2mm]},
  node distance=9mm,
  blk/.style={draw, rounded corners=2pt, minimum height=8mm,
              minimum width=36mm, align=center, font=\footnotesize,
              inner sep=3pt},
  neut/.style={blk, fill=gray!10},
  allow/.style={blk, fill=teal!15, draw=teal!60!black},
  deny/.style={blk, fill=red!10, draw=red!60!black},
  human/.style={blk, fill=violet!12, draw=violet!60!black},
  xor/.style={diamond, draw, fill=white, minimum size=5.5mm,
              inner sep=0pt, font=\scriptsize},
  lbl/.style={font=\scriptsize, inner sep=1.5pt}
]
% main column
\node[neut] (start) {\texttt{open()} on a file};
\node[neut, below=of start] (prot) {In protected table?};
\node[neut, right=20mm of prot] (normal) {Normal open};

\node[neut, below=of prot] (state) {State of $(u,f)$ pair};
\node[xor, below=5mm of state] (xor) {$\times$};

\node[neut, below=16mm of state] (neutral)
  {Neutral\\ check pre-filter};
\node[allow, left=20mm of neutral] (auto)
  {Auto-approved\\ no human needed};
\node[deny, right=20mm of neutral] (autod)
  {Auto-denied\\ window active};

\node[neut, below=of neutral] (matrix) {Role $\times$ domain allows?};

% outcomes
\node[human, below=10mm of matrix] (admin)
  {Sleep on wait queue\\ admin decides};
\node[allow] (allowed) at (auto |- admin) {Open allowed\\ fd returned};
\node[deny] (denied) at (autod |- admin) {Open denied\\ \texttt{EPERM} returned};
\node[deny, below=10mm of admin] (tout)
  {Timeout / signal\\ error; state unchanged};

% edges
\draw[->] (start) -- (prot);
\draw[->] (prot) -- node[lbl, right] {yes} (state);
\draw[->] (prot) -- node[lbl, above] {no} (normal);

\draw[->] (state) -- (xor);
\draw[->] (xor.south) -- (neutral.north);
\draw[->] (xor.west) -| (auto.north);
\draw[->] (xor.east) -| (autod.north);

\draw[->] (neutral) -- (matrix);
\draw[->] (matrix) -- node[lbl, right] {yes} (admin);
\draw[->] (matrix.east) -| node[lbl, near start, above] {no} (denied.north);

\draw[->] (auto) -- (allowed);
\draw[->] (autod) -- (denied);
\draw[->] (admin.west) -- node[lbl, above] {yes}
  node[lbl, below, align=center] {update\\[-1pt]counters} (allowed.east);
\draw[->] (admin.east) -- node[lbl, above] {no}
  node[lbl, below, align=center] {update\\[-1pt]counters} (denied.west);
\draw[->] (admin.south) -- node[lbl, right] {timeout / signal} (tout.north);
\end{tikzpicture}
\caption{Flow of a file \texttt{open()} request. The purple box involves the
human admin, green boxes allow the open, and red boxes deny or abort it. Only
manual \texttt{yes}/\texttt{no} decisions update trust counters.}
\label{fig:flow}
\end{figure*}

\subsection{Sleeping Processes and Approval Workflow}
Section~\ref{sec:design} and Figure~\ref{fig:flow} show \emph{when} a request has to wait for the administrator. This subsection explains \emph{how} the waiting and the answering work.

\paragraph{Sleeping.}
If a request needs a human decision, the calling process is blocked inside its \texttt{open()} call. The kernel puts the calling process to sleep with \texttt{wait\_event\_interruptible\_timeout(wq, condition, timeout)}~\cite{wq}.  This is a Linux kernel macro that puts the current process to sleep until a specific condition becomes true, a timeout expires, or a signal interrupts it. Its arguments are the \emph{wait queue} \texttt{wq} (the kernel's list of processes that are asleep until some event occurs), the wake-up \texttt{condition}, and \texttt{timeout} (the maximum time to sleep). A sleeping process uses no CPU. Here the \texttt{condition} is that an administrator has made a decision for the request, and the decision itself (yes or no) is stored with the request. The process wakes in one of three ways, whichever comes first:
\begin{itemize}
    \item the \texttt{condition} becomes true, because the administrator wrote a decision.
    \item the \texttt{timeout} of 5 minutes expires.
    \item a signal arrives (such as \texttt{SIGINT}). The wait is \emph{interruptible} for this reason, so a user can still interrupt a stuck program.
\end{itemize}

The return value of the macro decides how the file access request proceeds.

\paragraph{Answering.}
The admin can manage all file access decisions through the approval interface \path{/proc/file_open_approval}. Reading this file lists the pending requests, each with its file ID and user ID, together with the file's inode number and major and minor device numbers. Writing \texttt{yes <file ID> <user ID>} or \texttt{no <file ID> <user ID>} records the decision and wakes the waiting process.

Manually denied requests return a permission error, timed-out requests return a timeout error and interrupted requests return an interrupt error. 
A $(\text{user}, \text{file})$ pair's consecutive counters and time windows are updated only on a manual approval or denial. Timeouts and signal interruptions leave the pair's learned state untouched.

If multiple file open requests are issued from the same user, the \path{/proc/file_open_approval} output deduplicates the pending list so the administrator is not flooded with repeated entries.

\subsection{Reloads and Safeguards}\label{sec:fmstate}
The registration daemon re-runs whenever the protected-file list \texttt{(f\_list.txt)} or a listed file changes (Section~\ref{sec:design}), and the kernel must stay correct while this happens. This subsection explains how a reload preserves what the system has learned, and then the safeguards that keep the mediation from being bypassed or broken.

\subsubsection{\textbf{Keeping learned state across reloads}}
A naive daemon would re-uploading everything from scratch on every edit and that would reset the file IDs the administrator uses, disrupting the active monitoring state, wipe the entire kernel protected file table and the learned trust states. To avoid this, the daemon records previously registered file in a state file in the disk, \path{/etc/security/.fm_state} (with \texttt{0600} permissions). The current boot ID, the next unused file ID, and the list of tuples $(inode, major, minor, file\_id, domain\_id)$ registered previously. On each run it compares the list against this record. Files that are already registered keep their file IDs, and the daemon takes one of three paths.

\begin{itemize}
    \item \textbf{Incremental update:} If files were only added, the daemon writes just the new entries to the kernel and leaves the kernel state untouched.

    \item \textbf{Soft reset:} If a file was removed, or the boot ID changes (since a reboot would leave the kernel protected-files table empty), the daemon clears the protected-file table and re-uploads the list preserving the file IDs for the remaining files. A soft reset rebuilds the table but preserves all learned $(\text{user}, \text{file})$ trust states.

    \item \textbf{Hard reset:} Writing \texttt{2} to the reset file clears both the protected-file table and all learned trust states. This is so that historical trust can be revoked by the admin for any reason.
\end{itemize}

As a safeguard against editors that truncate \texttt{f\_list.txt} mid-save, if the daemon sees an empty list when prior entries exist, it keeps the current state instead of clearing the table.

\subsubsection{\textbf{Safeguards}}
We have implemented the following safeguards to protect against spoofing, data loss, deadlock, tampering and races:

\paragraph{\textbf{Keeping the mediation from being bypassed.}}
We have two safeguards in place for this. 

First, we resolve symlinks via \texttt{O\_PATH} and in addition to that, \texttt{fm\_updater} rejects any regular file that has more than one hard link pointing to its underlying inode because a file with several \emph{hard links} has several equally valid paths, possibly in different domains, so the domain derived from a path would be ambiguous. Omitting files with hard links is one of the limitations of our current model, as discussed in Section~\ref{sec:limitations}. 

Second, our check in \path{do_sys_openat2()} needs the file's inode and device numbers, and these are known only after the kernel has found the file that the path points to. This is done by the kernel function \path{do_filp_open()}, which finds the file, runs the usual permission checks and opens it inside the kernel. The result is a kernel object that represents the open file. The calling process cannot access this object. Instead, the process must use a \emph{file descriptor} which is an integer returned by \texttt{open()}. \path{do_sys_openat2()} only assigns this file descriptor to the process at the very end, after \path{do_filp_open()} has finished. We place our check right before this assignment. So the order is: the kernel opens the file, we run our access check (table lookup, trust state, and if needed, pre-filter and admin approval), and only then does the process receive a file descriptor. If the request is denied, we close the file again and return an error. The process never receives a file descriptor, so it never gets to access the file.

But if the file is opened with the \texttt{O\_TRUNC} flag which asks for the file's existing contents to be erased as part of opening, and \path{do_filp_open()} does this erasing itself. So an open request with \texttt{O\_TRUNC} would wipe a protected file to zero bytes before our mechanism even gets a chance to deny it. To prevent this, we remove \texttt{O\_TRUNC} before calling \path{do_filp_open()}, remember that truncation was requested, and only after the request is approved do we run the truncation on the file.

\paragraph{\textbf{Protecting the mechanism itself.}}
The daemon opens protected files in order to \texttt{fstat()} them, so without an exception its own opens would sleep waiting for an approval it should never need. On the first write to \texttt{securityfs}, the kernel therefore records the writer's (registration daemon) inode and device, and from then on a process bypasses the approval hook only if its executable matches this record \emph{and} it holds \path{CAP_SYS_ADMIN}. 

Since the whole mechanism trusts the registration daemon's executable, it is placed in the self-protection domain $D_8$ together with the protected-file list (Table~\ref{tab:domains}) so that non-admin users cannot tamper with it. The interfaces are guarded as well. The \texttt{securityfs} files are created write-only (\texttt{0200}) and \path{/proc/file_open_approval} with mode \texttt{0644}, and in addition to these modes the kernel requires \path{CAP_SYS_ADMIN} for every write to either interface. Unprivileged users can therefore neither alter the protected-file table nor forge approvals.

\paragraph{\textbf{Concurrency.}}
Every \texttt{open()} on the system looks the table up, while the daemon may be updating it at the same time. Lookups use Read-Copy-Update (RCU), which lets readers proceed without taking a lock. Updates to the kernel's protected-file table and to the list of waiting requests uses spinlocks.

\subsection{A Worked Example}\label{subsec:example}
Suppose Alice, a regular user (role $R_4$), repeatedly opens a protected configuration file (domain $D_3$, file ID $7$). Because the matrix entry for $(R_4, D_3)$ is $1$, the request passes the pre-filter and wait for the administrator. Table~\ref{tab:example} traces Alice's pair with $m=n=3$, $T_0=D_0=60$\,s, and $w=z=2$, assuming instant admin responses.

The trace highlights four properties of the state machine: (1) three consecutive approvals earn the initial $60$\,s \AutoApp{} window ($t=95$\,s), during which opens proceed without prompting the administrator; (2) after the window expires, the counter $j$ is preserved, so the next three approvals earn a doubled $120$\,s window ($t=230$\,s); (3) a single denial after expiry discards the approval history and resets $j$ to $0$ ($t=360$\,s); and (4) distrust behaves symmetrically, entering a $60$\,s \AutoDeny{} window after three denials ($t=400$\,s).

\begin{table}[h]
    \caption{Worked example for one $(u,f)$ pair ($m=n=3$, $T_0=D_0=60$\,s, $w=z=2$).}
    \label{tab:example}
    \centering
    \footnotesize
    \setlength{\tabcolsep}{3.5pt}
    \begin{tabular}{l p{2.7cm} l l}
        \toprule
        $t$ (s) & Event & Manual? & State after \\
        \midrule
        0        & Opens; admin approves          & Yes          & \Neutral{} ($a{=}1, j{=}0$) \\
        40       & Opens; admin approves          & Yes          & \Neutral{} ($a{=}2, j{=}0$) \\
        95       & Admin approves ($a{=}m$)       & Yes          & \AutoApp{} ($60$\,s, $j{=}1$) \\
        120      & Allowed immediately            & No           & \AutoApp{} ($j{=}1$) \\
        170--230 & Expired; 3 approvals           & Yes ($\times 3$) & \AutoApp{} ($120$\,s, $j{=}2$) \\
        300      & Allowed immediately            & No           & \AutoApp{} ($j{=}2$) \\
        360      & Expired; admin denies          & Yes          & \Neutral{} ($d{=}1, j{=}0$) \\
        380--400 & 2 more denials ($d{=}n$)       & Yes ($\times 2$) & \AutoDeny{} ($60$\,s, $j{=}1$) \\
        420      & Refused (\texttt{EPERM})       & No           & \AutoDeny{} ($j{=}1$) \\
        \bottomrule
    \end{tabular}
\end{table}
\section{Formal Analysis}
\label{sec:formal_analysis}
In this section we give an analytical argument on \textit{why} this mechanism should reduce admin fatigue while also protecting the sensitive files.

Let $K$ be the set of protected files.

We have cardinality $|K| = k$

Let $U$ be the set of active users issuing file open requests on protected files in the system.

Let $P = U \times K$ be the set of $(user, file)$ active pairs that issue requests; $p = |P|$, so $p = |U|k$.

\subsubsection*{\textbf{Parameters}}
\begin{itemize}
    \item $m \in \mathbb{Z}^+$: the \textit{trust threshold}, the number of consecutive approvals to go into auto-approved state.

    \item $n \in \mathbb{Z}^+$: the \textit{distrust threshold}, the number of consecutive disapprovals to go into auto-denied state.

    \item $T_0$: the initial approval window; $w > 1$: the GP multiplier for approval windows; $T_\text{max}$: the cap on approval windows; $T_\text{max} \ge T_0$

    \item $D_0$: the initial disapproval window; $z > 1$: the GP multiplier for disapproval windows; $D_\text{max}$: the cap on disapproval windows; $D_\text{max} \ge D_0$
\end{itemize}

Note that we count only the entries that pass through the access matrix.

The first approval window is $W_0 = T_0$. Each time a window is granted, the next one is $w$ times the previous one and never more than $T_\text{max}$. This gives, for the $j$-th window $(j = 0, 1, 2, \dots)$,

\[ W_j = min(T_0w^j, T_\text{max}) \]

The denial windows are denoted in the same way:

\[ V_j = min(D_0z^j, D_\text{max}) \]

\subsubsection*{\textbf{Number of growing cycles}}
We use $J$ and $J'$ to denote the number of cycles until $T_\text{max}$ and $D_\text{max}$ is reached (including the first cycle after reaching $T_\text{max}$ or $D_\text{max}$)

The first index $j$ as soon as the growing window reaches $T_{\max}$ (the lowest $j$) satisfies:
\[
    T_0 w^j \ge T_{\max} \implies w^j \ge \frac{T_{\max}}{T_0} \implies j \ge \log_w\!\left(\frac{T_{\max}}{T_0}\right)
\]

Since $j$ must be an integer, the first index that hits $T_{\max}$ is 
\[ \gamma = \left\lceil \log_w\!\left(\frac{T_{\max}}{T_0}\right) \right\rceil \]
Because our windows are \textbf{0-indexed}: $W_0, W_1, W_2, \dots, W_{\gamma}$,
counting from $0$ up to $\gamma$ (inclusive) gives $\gamma + 1$ windows in total.

And so we add + 1 to get the values of $J$ and $J'$:

\[ J = \lceil \log_w(\frac{T_\text{max}}{T_0}) \rceil + 1 \]

\[ J' = \lceil \log_z(\frac{D_\text{max}}{D_0}) \rceil + 1 \]

\subsubsection*{\textbf{Per-pair state machine}}
Each $(\mathit{user}, \mathit{file})$ pair has a state in
\[
  \{\Neutral{},\ \AutoApp{},\ \AutoDeny{}\},
\]
two streak counters $a$ (consecutive approvals) and $d$ (consecutive denials), and an escalation cycle counter $j$ (completed windows since the last opposing decision). Initially the state is \Neutral{} with $a = d = j = 0$.

\begin{itemize}
  \item In \Neutral{}, a request is queued and \emph{one manual decision} is made by the admin.
        \begin{itemize}
          \item ``Yes'': $a \leftarrow a + 1$, $d \leftarrow 0$ (and $j \leftarrow 0$ if the prior decision or window was a denial). Now if $a = m$, the pair enters \AutoApp{} for time $W_j = \min(w^j T_0,\, T_{\max})$, and then we set $j \leftarrow j + 1$ and $a \leftarrow 0$.
          \item ``No'': $d \leftarrow d + 1$, $a \leftarrow 0$ (and $j \leftarrow 0$ if the prior decision or window was an approval). Now if $d = n$, the pair enters \AutoDeny{} for time $V_j = \min(z^j D_0,\, D_{\max})$, and then we set $j \leftarrow j + 1$ and $d \leftarrow 0$.
          \item Timeout (admin did not answer within 5 minutes): this single request is refused, and $a$, $d$, and $j$ do not change.
        \end{itemize}
  \item In \AutoApp{} (resp.\ \AutoDeny{}) every request is allowed (resp.\ refused) with \emph{no} manual decision. When the window expires, the pair returns to \Neutral{} with $a = d = 0$. The counter $j$ is kept.
\end{itemize}

\subsubsection*{\textbf{Base Model}}
Let the base model be that the admin approves every single file open request. $F_{\text{base}} (N)$ is the number of manual approvals the admin would have to make in the base model when $N$ number of protected file open requests are issued.

\[ F_{\text{base}}(N) = N \]

where $N$ is the number of requests. Let $F_\text{app}(T)$ be the maximum number of manual decisions the admin can to make in our proposed model in time interval $[0, T]$ assuming everything is approved.

\subsection*{Results}
\begin{proposition}\label{thm:pair}
    For one pair of (user, file), if the admin approves every manual request of that pair in time $[0, T]$, where $T$ is greater than the time taken to reach $T_{\max}$ including $T_\text{max}$ and let $N(T)$ be the number of requests that pair issues in $[0,T]$, then the number of manual decisions $F(T)$ for that pair satisfies

    \[ F(T) \le \min\left\{ N(T), m\left(J + \left\lceil \frac{T - \left[\frac{T_0(w^{J-1} - 1)}{(w - 1)} + T_\text{max} \right]}{T_\text{max}} \right\rceil\ \right) \right\} \]
\end{proposition}

\begin{proof}
    In this proof, we are assuming that the admin takes 0 time to make an approval decision.
    
    \textbf{Step 1: The first bound.}
    Each manual decision answers exactly one distinct request, so there can never be more manual decisions than requests. Hence $F(T) \le N(T)$.

    % \medskip
    We will now find the maximum possible number of windows in time $T$ and we use it to find the second upper bound.
    Because the admin always approves, the pair goes through the following:
    \begin{enumerate}
      \item stays in \textsc{Neutral} for \emph{exactly} $m$ manual
            approvals, then
      \item enters \AutoApp{} for a window of length $W_j$ in
            cycle $j$ (with $j = 0, 1, 2,\dots$), then
      \item returns to \textsc{Neutral} and starts cycle $j+1$.
    \end{enumerate}

    \medskip
    \textbf{Step 2: Count the finished windows before $T_\text{max}$ is reached.}
    $J$ counts windows up to and including the first one of length $T_\text{max}$. Therefore the number of decisions the admin will have to make is $mJ$. \hfill (\refstepcounter{equation}\theequation\label{eq:eqn1})

    \medskip
    \textbf{Step 3: Counting the rest of the windows.}
    The time left after $T_\text{max}$ is reached can be written as shown below:
    \begin{equation}\label{eq:eqn2}
        T - \left[\frac{T_0(w^{J-1} - 1)}{(w - 1)} + T_\text{max} \right]
    \end{equation}

    Now we need to find the number of cycles. The cycles go in intervals of $T_\text{max}$. This can be done by dividing~\eqref{eq:eqn2} by $T_\text{max}$ and taking the ceiling of it.

    \begin{equation}\label{eq:eqn3}
        \left\lceil \frac{T - \left[\frac{T_0(w^{J-1} - 1)}{(w - 1)} + T_\text{max} \right]}{T_\text{max}} \right\rceil\
    \end{equation}

    Now that we have the number of cycles after $T_\text{max}$ was first reached, the number of times the admin would have to make a decision would be $m$ times ~\eqref{eq:eqn3}.

    \begin{equation}\label{eq:eqn4}
        m\left(\left\lceil \frac{T - \left[\frac{T_0(w^{J-1} - 1)}{(w - 1)} + T_\text{max} \right]}{T_\text{max}} \right\rceil\ \right)
    \end{equation}

    \textbf{Step 4: Adding up to get total number of decisions.}
    In order to arrive at the total number of decisions the admin has to take, we need to add~\eqref{eq:eqn1} which is the total number of decisions before $T_\text{max}$ and~\eqref{eq:eqn4} which is the total number of decisions after $T_\text{max}$.

    \[ mJ +  m\left(\left\lceil \frac{T - \left[\frac{T_0(w^{J-1} - 1)}{(w - 1)} + T_\text{max} \right]}{T_\text{max}} \right\rceil\ \right)\]

    \[= m\left(J + \left\lceil \frac{T - \left[\frac{T_0(w^{J-1} - 1)}{(w - 1)} + T_\text{max} \right]}{T_\text{max}} \right\rceil\ \right) \]    
    This combining with Step 1 proves the proposition.
\end{proof}

\begin{corollary}\label{cor:pairs}
    Let $P$ be the set of active $(u,f)$ pairs, $p=|P|$, and
    $N_{\mathrm{tot}}(T)=\sum_{(u,f)\in P}N_{u,f}(T)$ the total number of
    requests across all pairs in $[0,T]$.
    Assuming the admin approves every manual request and that pairs evolve
    independently and with $\Delta=\frac{T_0(w^{J-1}-1)}{w-1}+T_{\max}$ where $T > \Delta$

    The total number of manual decisions satisfies

    \[ F_\text{sys}(T) = \sum_{(u, f) \in P} F_\text{u, f}(T) \le 
    \min \left\{ N_\text{tot}(T), p \cdot m \left(J + \left\lceil \frac{T -  \Delta }{T_\text{max}} \right\rceil\ \right) \right\} \]

\end{corollary}

\begin{proof}
    From Proposition~\ref{thm:pair}, for a single $(u, f)$ pair, the decision count is bounded by:

    \[ F_\text{u, f}(T) \le \min\left\{ N_\text{u, f}(T), m\left(J + \left\lceil \frac{T - \left[\frac{T_0(w^{J-1} - 1)}{(w - 1)} + T_\text{max} \right]}{T_\text{max}} \right\rceil\ \right) \right\} \]

    Summing over $P$ gives $F_\text{sys} \le N_\text{tot}$ and $F_\text{sys} \le p \cdot m \left(J + \left\lceil \frac{T -  \Delta }{T_\text{max}} \right\rceil\ \right)$.

    This proves the corollary.
\end{proof}

\begin{corollary}[Fatigue ratio]\label{cor:ratio}
    Let $\lambda > 0$ be the minimum request arrival rate ($N(T) \ge \lambda T$). The ratio of the number of decisions the admin has to make using the proposed model to the base model is bounded by

\[
lim_\mathrm{T \to \infty} \frac{F(T)}{N(T)} \le \rho = \frac{m}{\lambda T_\mathrm{max}}
\]

\end{corollary}

\begin{proof}
    Let $\Delta=\frac{T_0(w^{J-1}-1)}{w-1}+T_{\max}$. $\Delta$ is basically the time taken from the start to reach $T_\mathrm{max}$. From Proposition~\ref{thm:pair}, the number of decisions taken by the admin for a single $(u, f)$ pair is bounded by:

    \[ 
    F_\text{u, f}(T) \le \min\left\{ N_\text{u, f}(T), m\left(J + \left\lceil \frac{T - \Delta}{T_\text{max}} \right\rceil\ \right) \right\} 
    \]

    Now, taking the ratio of $F(T)$ to $N(T)$

    % \[
    % \frac{F(T)}{N(T)} = \frac{m\left(J + \left\lceil \frac{T - \Delta}{T_\text{max}} \right\rceil\ \right)}{\lambda T}
    % \]

    \begin{equation}\label{eq:ratio}
        \frac{F(T)}{N(T)} \le \frac{mJ}{\lambda T} + \frac{m}{\lambda T}\left\lceil\frac{T - \Delta}{T_\mathrm{max}}\right\rceil
    \end{equation}

    % \[
    % \lim_\mathrm{T \to \infty} \frac{F(T)}{N(T)} = \lim_\mathrm{T \to \infty} \left(\frac{mJ}{\lambda T} + \frac{m}{\lambda T}\left\lceil\frac{T - \Delta}{T_\mathrm{max}}\right\rceil \right)
    % \]

    According to the Sandwich theorem, $\frac{T - \Delta}{T_{\text{max}}} \le \left\lceil \frac{T - \Delta}{T_{\text{max}}} \right\rceil < \frac{T - \Delta}{T_{\text{max}}} + 1$

    Dividing by $T$ and taking the limit as $T \to \infty$ we get

    \begin{equation}\label{eq:sandwich}
        \begin{aligned}
            \lim_{T \to \infty}\left(\frac{1}{T_\mathrm{max}} - \frac{\Delta}{T \cdot T_\mathrm{max}} \right) &\le \lim_{T \to \infty} \left(\frac{1}{T} \left\lceil \frac{T - \Delta}{T_{\text{max}}} \right\rceil \right) \\
            &< \lim_{T \to \infty}\left(\frac{1}{T_\mathrm{max}} - \frac{\Delta}{T \cdot T_\mathrm{max}} + \frac{1}{T} \right)
        \end{aligned}
    \end{equation}

    As $T \to \infty$, both the left and right terms evaluate to $\frac{1}{T_\text{max}}$.

    Evaluating both terms in Equation~\ref{eq:ratio} in the limit:

    \begin{equation}
        \lim_{T \to \infty} \frac{F(T)}{N(T)} \le \frac{m}{\lambda}
        \left[ \lim_{T \to \infty} \frac{J}{T} + \lim_{T \to \infty}
        \left( \frac{1}{T} \left\lceil \frac{T - \Delta}{T_{\text{max}}} \right\rceil \right) \right]
    \end{equation}

    Using Equation~\ref{eq:sandwich}, we get

    \begin{equation}
        \lim_{T \to \infty} \frac{F(T)}{N(T)} \le \frac{m}{\lambda T_\text{max}} = \rho
    \end{equation}

    We want $\rho < 1$ so the admin makes fewer decisions than the baseline.

    \[
    \frac{m}{\lambda T_\text{max}} < 1 \Longleftrightarrow \lambda > \frac{m}{T_\text{max}}
    \]

    In simple words, $\lambda T_{\text{max}} > m$ means the user must open the file more than $m$ times per maximum window $T_{\text{max}}$.
    As long as the user is reasonably active $(\lambda > \frac{m}{T_\text{max}})$, $\rho$ is strictly less than 1.
    
\end{proof}

\begin{remark}[Boundary Case]\label{rem:boundary}
    If $\lambda \le \frac{m}{T_{\max}}$, the fatigue ratio yields $\rho \ge 1$, indicating that for infrequent file opens, the system defaults to checking every request manually ($F(T) = N(T)$). Thus, the lower bound on decision reduction is bounded by user activity: high activity ($\lambda \gg \frac{m}{T_{\max}}$) maximizes fatigue reduction ($\rho \to 0$), whereas infrequent access maintains strict per-request administrative oversight.
\end{remark}

\begin{proposition}\label{thm:denial}
    For an unauthorized $(u, f)$ pair for which the admin denies every manual request in $[0, T]$, let $T$ be greater than the time taken to reach $D_{\max}$ including $D_\text{max}$ and let $N(T)$ be the number of requests issued by this pair in $[0, T]$, then the number of manual denials $F_{\text{deny}}(T)$ satisfies

    \[
        F_{\text{deny}}(T) \le \min\left\{ N(T),\ n\left(J' + \left\lceil \frac{T - \left[\frac{D_0(z^{J'-1} - 1)}{z - 1} + D_{\max}\right]}{D_{\max}} \right\rceil \right) \right\}
    \]
\end{proposition}

\begin{proof}
    Because the admin denies every manual request, the approval counter remains $a = 0$ and the pair alternates strictly between \textsc{Neutral} (for $n$ manual denials) and \textsc{AutoDeny} (for window $V_j = \min(D_0 z^j, D_{\max})$, during which all arriving requests are rejected automatically with zero manual decisions).
    Substituting $(n, D_0, z, D_{\max}, J', z)$ for $(m, T_0, w, T_{\max}, J, w)$ in the proof of Proposition~\ref{thm:pair} gives us the bound. Since the second term in the minimum depends only on $T$ and system parameters, it remains constant as $N(T) \to \infty$.
\end{proof}

\begin{corollary}\label{cor:rejectionsratio}
    Suppose a $(u, f)$ pair in $[0, T]$ receives $k$ isolated denials, each resetting $a \leftarrow 0$ and $j \leftarrow 0$ without reaching $d = n$, while all other manual requests are approved. Then the total number of manual requests $F_k(T)$ satisfies

    \begin{equation}\label{eqn:cor}
        F_k(T) \le F_\text{app}(T) + k(mJ + m)
    \end{equation}

    And the ratio of the fatigue stays the same

    \begin{equation}\label{cor2}
        \lim_{T \to \infty} \frac{F_k(T)}{N(T)} \le \frac{m}{\lambda T_\text{max}} = \rho
    \end{equation}
    
\end{corollary}

\begin{proof}
    Each denial costs $1$ manual decision and discards at most $m-1$ prior approvals and resets $j \leftarrow 0$. This means the pair would need to do at most $J$ cycles before reaching $T_\text{max}$ again. This costs an additional $mJ$ approvals. For each reset, the number of additional manual approvals the pair needs to go through is 
    \[ (mJ + (m-1) + 1) = (mJ + m) \].

    Therefore, for $k$ isolated denials, the total number of manual decisions is at most:
        \[
            F_k(T) \le F_\text{app}(T) + k(mJ + m)
        \]

    Dividing this by $N(T) \ge \lambda T$ and taking the limit $T \to \infty$:

    \[
        \lim_{T \to \infty} \frac{F_k(T)}{N(T)} \le \lim_{T \to \infty}\frac{F_\text{app}(T)}{N(T)} + \lim_{T \to \infty}\frac{k(mJ + m)}{\lambda T}
    \]

    From Corollary~\ref{cor:ratio}, 
    \[ \displaystyle \lim_{T \to \infty} \frac{F_\text{app}(T)}{N(T)} \le \frac{m}{\lambda T_{\max}} = \rho \].

    Since $k, m, J,$ and $\lambda$ are all fixed constants, the extra penalty term shrinks to zero: 
    \[\lim_{T \to \infty} \frac{k(mJ + m)}{\lambda T} = 0\] 
    
    So the overall ratio is:
    \[
        \lim_{T \to \infty} \frac{F_k(T)}{N(T)} \le \frac{m}{\lambda T_{\max}} = \rho
    \]
    This proves the corollary.
\end{proof}

\subsubsection*{\textbf{A worked example}}
For the purpose of illustration, we are using slightly lower values. All time values is in seconds.
We use $T_0 = 60$, $T_\text{max} = 3600$, $T = 10,000$, $w = 2$, $m = 3$.
Let the rate at which the file open requests are issued be $\lambda$.

The base model scales with $\lambda \cdot N(10,000) \approx \lambda \cdot 10,000$

According proposition~\ref{thm:pair}, the proposed model upper bound calculates to $24$.

Proposition~\ref{thm:pair} says, $F(T) \le \min\{N(T), 24\}$.

\begin{table}[h]
    \caption{Table showing base vs. proposed model}
    \label{tab:bvp}
    \centering
    \small
    \begin{tabular}{llll}
        \toprule
        Request Rate & $N(10,000)$ & Proposed (max) & Reduction (at least) \\
        \midrule
        $1$ per 5 minutes & $\sim33$ & 24 & $\sim27\%$ \\
        $1$ per minute & $\sim167$ & 24 & $\sim86\%$\\
        $1$ per 10 seconds & $1000$ & 24 & $\sim97.6\%$ \\
        $1$ per second & $10,000$ & 24 & $\sim99.76\%$\\
        \bottomrule
    \end{tabular}
\end{table}

\section{Evaluations}\label{sec:evaluations}
To evaluate our proposed model, we designed four automated benchmarks to measure number of admin decisions against total number of requests under different conditions and validate mathematical bounds established in Section \ref{sec:formal_analysis}. We also do a latency benchmarking to measure system overhead during file opens.

\subsection{Constant Request Rate Evaluation}
\subsubsection{\textbf{Methodology and Setup}}
The evaluation was conducted on an Ubuntu Virtual Machine loaded with Linux 6.1 LTS kernel. We used a bash script that continuously issue file opens requests against a protected file every 2 seconds. To simulate a human administrator, a background process checked \path{/proc/file_open_approval} and immediately gave approvals. 

We performed two evaluations:
\begin{enumerate}
    \item \textbf{15 Minutes benchmark:} For this, we scaled the time parameters down ($T_0 = 5$s, $T_{max} = 120$s).
    \item \textbf{6 Hours benchmark:} We also ran an extended benchmark using the parameters ($T_0 = 60$s, $T_{max} = 3600$s).
\end{enumerate}
In both tests, the trust threshold ($m$) was set to 3, and the GP multiplier ($w$) was set to 2.

\subsubsection{\textbf{Empirical Validation of Fatigue Bounds}}
\begin{figure}[h]
  \centering
\includegraphics[width=\linewidth]{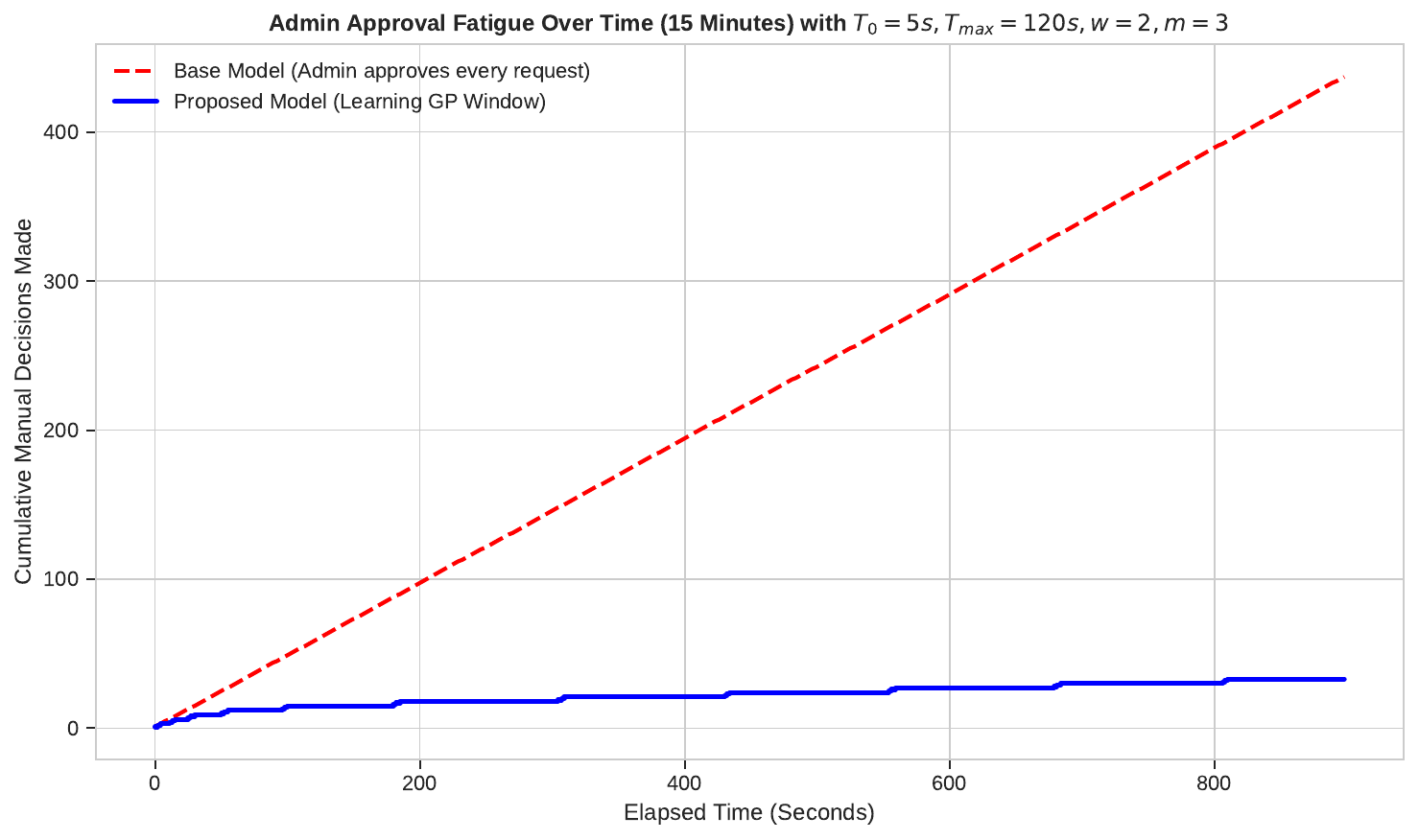}
  \caption{Admin Approval Fatigue Over Time (15 Minutes) with $T_0 = 5s, T_{max} = 120s, w = 2, m = 3$.}
  \label{fig:fatigue_graph}
\end{figure}

Under the 15-minute benchmark, the system processed $N = 437$ file open requests. The base model would require 437 manual decisions. Using Proposition \ref{thm:pair}, the theoretical upper bound for manual decisions in this timeframe is $F(900) \le 36$. Our empirical result gave exactly $33$ manual decisions and reduced administrative effort by 92.45\% and staying within the mathematical bound defined in Proposition \ref{thm:pair}.  As shown in Figure \ref{fig:fatigue_graph}, once the system reaches the maximum auto-approval window ($T_{max}$), the cumulative decision curve flattens significantly and only requires approvals once in a while.

For the 6 hour benchmark, using Proposition \ref{thm:pair}, the theoretical upper bound for manual decisions in this timeframe would be $F(21600) \le 33$. Out of 9,825 total requests, the administrator was prompted only 27 times, achieving a 99.73\% reduction in decision fatigue.

\subsection{Synthetic Evaluation}
Our constant rate benchmarks are good for checking the theoretical bounds but they do not really show how a real system behaves. So we wrote a 2-hour evaluation script that changes the request arrival rate, adds human think delays and mixes approvals, isolated denials, continuous denials and timeouts.

\subsubsection{\textbf{Methodology and Setup}}
We scaled the kernel parameters to $T_0 = 30\text{ s}$, $T_{max} = 600\text{ s}$, and $D_{max} = 900\text{ s}$, with $m = n = 3$, $w = 2$, and $z = 3$. For each request, a regular user (UID 1000) calls \texttt{open()} on a single protected file and logs the returned \texttt{errno} (this tells the specific failure reason when the file open is blocked). A simulated admin checks \path{/proc/file_open_approval} every 0.1~s, sleeps for a random "time to think" and writes \texttt{yes} or \texttt{no} back to the proc file.

The 2-hour run is split into six phases to test different parts of the state machine:

\begin{itemize}
    \item \textbf{Phase~1 (0--30~min). }Uses normal exponential inter-arrival times (mean 3.0~s, bounded 1.0--8.0~s) with all prompts approved after 1--6~s to test initial trust growth up to $T_{max}$. 

    \item \textbf{Phase~2 (30--54~min). }Keeps a similar rate (mean 3.0~s, 0.5--9.0~s) with slower responses (2--10~s), where the admin gives two isolated "no" decisions (never reaching auto disapproval state) to test Corollary~\ref{cor:rejectionsratio} and also ignores one prompt to verify that wait-queue timeouts deny the request without changing the learned state. 
    
    \item \textbf{Phase~3 (54--72~min). }Sends a heavy burst (mean 0.8~s, 0.3--2.5~s) with slower admin approvals (3--12~s) to see how active windows handle sudden traffic. 
    
    \item \textbf{Phase~4 (72--86.4~min). }Switches to sparse opens with uniform gaps between $0.60 \times T_{max}$ and $1.15 \times T_{max}$ (360--690~s, 2--8~s think time) to test the boundary case in Remark~\ref{rem:boundary}. 
    
    \item \textbf{Phase~5 (86.4--105.6~min). }Sends rapid unauthorized attempts (mean 1.5~s, 0.5--3.0~s) where the admin denies everything (1--5~s delay) to get the pair to \textsc{AutoDeny} state and scale it by $z=3$ up to $D_{max}$.
    
    \item \textbf{Phase~6 (105.6--120~min). }Goes back to normal traffic (mean 3.0~s, 1.0--8.0~s) and resumes approvals (1--6~s delay) to check recovery after the penalty window expires.
\end{itemize}

\subsubsection{\textbf{Empirical Findings}}
Across the 2-hour run, the system processed $N = 2,864$ file open requests (average rate $\lambda = 0.398\text{ req/s}$). The base model would need $2,864$ manual decisions, whereas our learning model only prompted the admin $72$ times ($58$ approvals and $14$ denials), handled $2,791$ requests automatically ($2,138$ auto-approved and $653$ auto-denied), and timed out $1$ request in Phase~2. This gives an overall fatigue ratio of $0.0251$ and admin effort is reduced by $97.49\%$.

\begin{figure*}[t]
    \centering
    \includegraphics[width=\textwidth]{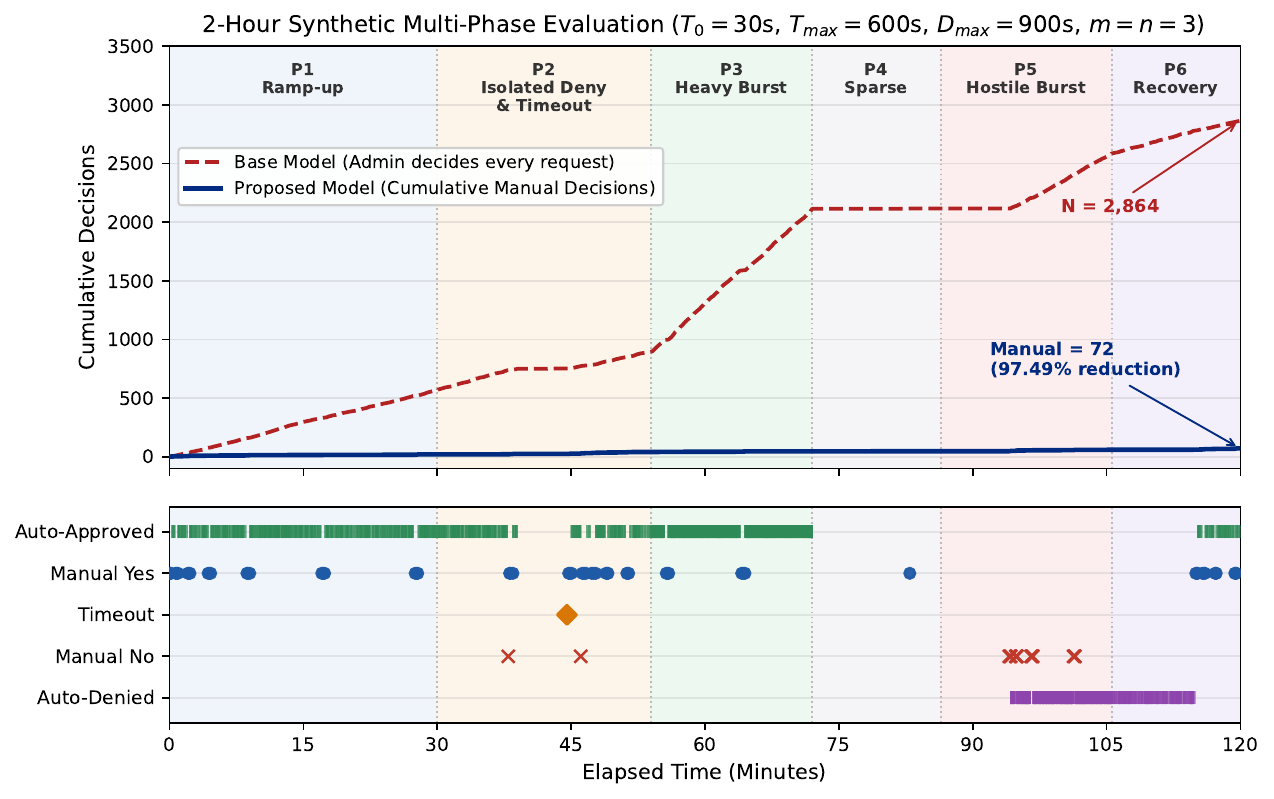}
    \caption{2-hour synthetic multi-phase evaluation ($T_0 = 30\text{ s}$, $T_{max} = 600\text{ s}$, $D_{max} = 900\text{ s}$, $m = n = 3$). Top: cumulative base-model decisions vs.\ proposed-model manual decisions. Bottom: per-request outcome timeline across Phases~1--6.}
    \label{fig:synthetic_2h}
\end{figure*}

\begin{table}[h]
\centering
\caption{Per-phase breakdown of the 2-hour synthetic evaluation ($T_0 = 30\text{ s}$, $T_{max} = 600\text{ s}$, $D_{max} = 900\text{ s}$, $m = n = 3$).}
\label{tab:synthetic_phases}
\footnotesize
\begin{tabular}{lrrrrrrr}
\toprule
\textbf{Phase} & \textbf{Total} & \textbf{Man.} & \textbf{Yes/No} & \AutoApp{} & \AutoDeny{} & \textbf{TO} & \textbf{Red.} \\
\midrule
P1 & 569 & 21 & 21 / 0  &   548 &   0 & 0 & 96.31\% \\
P2 & 327 & 20 & 18 / 2  &   306 &   0 & 1 & 93.88\% \\
P3 & 1,217 &  6 &  6 / 0  & 1,211 &   0 & 0 & 99.51\% \\
P4 & 2 &  1 &  1 / 0  &     1 &   0 & 0 & 50.00\% \\
P5 & 470 & 12 &  0 / 12 &     0 & 458 & 0 & 97.45\% \\
P6 & 279 & 12 & 12 / 0  &    72 & 195 & 0 & 95.70\% \\
\midrule
\textbf{Total} & \textbf{2,864} & \textbf{72} & \textbf{58 / 14} & \textbf{2,138} & \textbf{653} & \textbf{1} & \textbf{97.49\%} \\
\bottomrule
\end{tabular}
\end{table}

As shown in Table~\ref{tab:synthetic_phases}, every phase matched our formal analysis in Section~\ref{sec:formal_analysis}. In Phase~1, the geometric window grew up to $T_{max}$ and auto-approved $548$ of $569$ requests. In Phase~2, the two isolated denials reset the window back to $T_0$ as expected from Corollary~\ref{cor:rejectionsratio} and caused a slight bump in prompts ($93.88\%$ reduction) without entering \textsc{AutoDeny} and the single timeout denied that open without affecting the state. During the Phase~3 burst, active auto-approval windows got $1,211$ of $1,217$ opens and only needed $6$ manual prompts ($99.51\%$ reduction). In Phase~4, only $2$ requests arrived and the first caught the tail end of Phase~3's window and the second needed manual approval after it expired which confirms Remark~\ref{rem:boundary} that sparse access falls back to manual checks. In Phase~5, $12$ manual denials was enough for the scaling \AutoDeny{} windows to automatically block the other $458$ unauthorized opens ($97.45\%$ reduction) and validated Proposition~\ref{thm:denial}. Finally, in Phase~6, the leftover penalty window from Phase~5 kept blocking the first $195$ requests until it expired, after which $12$ approvals rebuilt trust and auto-approved the remaining $72$ requests. Figure~\ref{fig:synthetic_2h} illustrates this full 2-hour trajectory.

\subsection{Multiple Pair and Security Evaluations}
We wrote a two-part automated script covering our security measures and a concurrent multi-pair test validating Corollary~\ref{cor:pairs}.

\subsubsection{\textbf{Methodology and Setup}}
The kernel parameters were set to $T_0 = 30\text{ s}$, $T_{max} = 600\text{ s}$, $m = 3$, and $w = 2$. This script creates two unprivileged users (Role $R_4$). Before each part, the script performs a hard reset so that all tables and trust states start clean.

\textbf{Part 1: Security Verification. }We populate \texttt{f\_list.txt} with \texttt{f\_list.txt} itself ($D_8$), an \texttt{/etc} target ($D_3$) plus a \texttt{/tmp} symlink pointing to it, a hard-linked file \texttt{(st\_nlink = 2)}, and regular \texttt{/tmp} files ($D_4$), then run nine automated tests \texttt{(T1–T9)}:

\begin{itemize}
    \item \textbf{Access control and isolation (T1, T2, T6): }Verifies immediate EPERM denials with no admin prompts for disallowed matrix entries ($R_2 \rightarrow D_3$) and self-protection isolation ($R_4 \rightarrow D_8$), as well as \texttt{CAP\_SYS\_ADMIN} enforcement against unprivileged writes to \path{/proc/file_open_approval} and \path{/sys/kernel/security/protect/reset}.

    \item \textbf{File and daemon safeguards (T3, T4, T5, T7): }Checks that deferred \texttt{O\_TRUNC} preserves file contents on denial and truncates only after approval, confirms \newline\texttt{fm\_updater} rejects hard links \texttt{(st\_nlink > 1)}, canonicalizes symlinks, preserves File IDs on incremental additions, and ignores empty \texttt{f\_list.txt} mid-save writes.

    \item \textbf{Concurrency and signals (T8, T9): }Verifies that four concurrent opens by the same user on one file collapse into a single \texttt{/proc} entry and wake together on one yes and that a signal interruption \texttt{(EINTR)} leaves the pair's streak untouched so $m = 3$ approvals are still required before \AutoApp{}.
\end{itemize}

\textbf{Part 2: Multiple Pair Evaluation: }
To validate Corollary~\ref{cor:pairs}, we protect three files (F1–F3) and run both unprivileged users against all three concurrently, forming $p = 6$ active (user, file) pairs over a 900 s (15-minute) run. Each pair issues \texttt{open()} calls with exponential inter-arrival times (means from 1.5 s to 3.5 s, bounded between 0.5 s and $3\times$ the mean). A single background responder simulates one administrator checking \path{/proc/file_open_approval} every 0.1 s and approving pending pairs sequentially after a 0.3–1.2 s uniform think delay. Each logs request outcomes (MANUAL\_APPROVED, AUTO\_APPROVED or error) so we can compare aggregate and per-pair decision counts against Corollary~\ref{cor:pairs}.

\subsubsection{\textbf{Empirical Findings}} All nine security and safeguard tests (\texttt{T1}--\texttt{T9}) passed with no failures, as summarized in Table~\ref{tab:sec_eval}.

\begin{table}[t]
\centering
\caption{Results of the functional security and safeguard verification tests (\texttt{T1}--\texttt{T9}).}
\label{tab:sec_eval}
\scriptsize
\begin{tabular}{@{}llll@{}}
\toprule
ID & Test Case & Res. & Observed Behavior \\
\midrule
T1 & Role-Domain Filter ($R_2 \to D_3$) & PASS & \texttt{EPERM} in 0.018~ms \\
T2 & Self-Protection ($R_4 \to D_8$) & PASS & \texttt{EPERM} in 0.009~ms \\
T3 & Deferred \texttt{O\_TRUNC} & PASS & Deny kept file contents; Approval erased them\\
T4 & Hard-Link Rejection & PASS & Skipped \texttt{nlink=2} inode \\
T5 & Symlink \& Dedup & PASS & Resolved to $D_3$ and skipped duplicate inode \\
T6 & Interface Tampering & PASS & \texttt{/proc} and \texttt{securityfs} writes failed (\texttt{EACCES}) \\
T7 & Inc. Reload \& Guard & PASS & FID preserved; empty ignored \\
T8 & Wait-Queue Dedup & PASS & 1 \texttt{/proc} line; single \texttt{yes} woke all 4 opens \\
T9 & \texttt{-EINTR} Invariance & PASS & Got \texttt{EINTR}; still needed $m=3$ before \AutoApp{} \\
\bottomrule
\end{tabular}
\end{table}

\begin{figure*}[t]
    \centering
    \includegraphics[width=\textwidth]{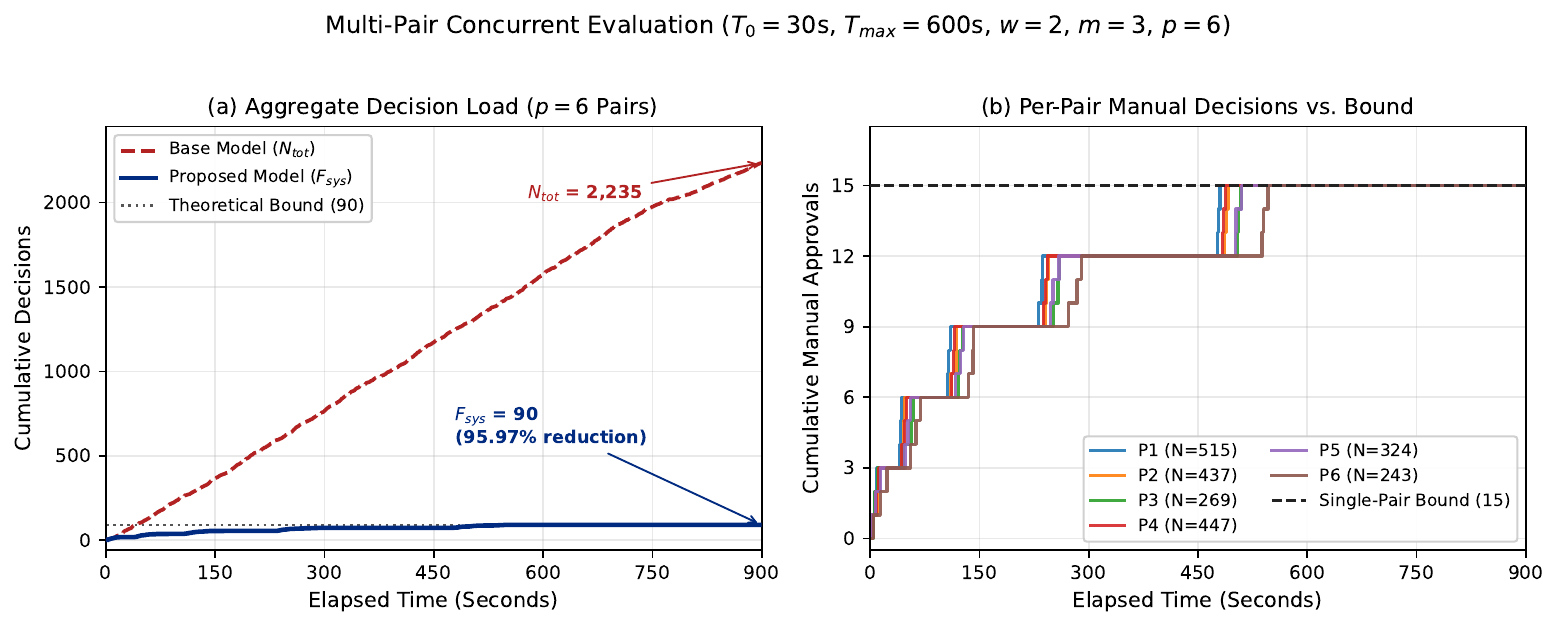}
    \caption{900~s multi-pair concurrent evaluation ($T_0 = 30\text{ s}$, $T_{max} = 600\text{ s}$, $w = 2$, $m = 3$, $p = 6$). (a) Aggregate base-model requests ($N_{tot}$) vs.\ proposed-model manual decisions ($F_{sys}$) against the Corollary~\ref{cor:pairs} upper bound. (b) Independent per-pair manual decision trajectories for \texttt{P1}--\texttt{P6} converging to the single-pair bound of $15$.}
    \label{fig:multipair_eval}
\end{figure*}

\textbf{Multi-Pair Concurrent Evaluation.} Over the 900~s run with $p=6$ active \texttt{(user, file)} pairs, the system handled $N_{tot}(900) = 2{,}235$ file open requests (aggregate rate $2.48$~req/s) with no errors. Under the base model, the admin would have had to manually decide on all $2{,}235$ requests. With our learning model, the admin only made $F_{sys}(900) = 90$ manual decisions while $2{,}145$ requests were auto-approved, giving a fatigue reduction of 95.97\%. As shown in Table~\ref{tab:multipair_eval}, every single pair needed 15 manual approvals which matches the theoretical single-pair upper bound of 15 and the system-wide bound of $6 \times 15 = 90$ from Corollary~\ref{cor:pairs}. This is shown in Figure~\ref{fig:multipair_eval}

\begin{table}[t]
\centering
\caption{Per-pair breakdown of the 900~s multi-pair concurrent evaluation ($T_0 = 30$~s, $T_{max} = 600$~s, $w = 2$, $m = 3$, $p = 6$).}
\label{tab:multipair_eval}
\small
\begin{tabular}{@{}cccccccc@{}}
\toprule
Pair & UID & FID & Total & Manual & Max Bnd & AutoApp & Red. \\
\midrule
P1 & 1005 & 1 & 515 & 15 & 15 & 500 & 97.09\% \\
P2 & 1005 & 2 & 437 & 15 & 15 & 422 & 96.57\% \\
P3 & 1005 & 3 & 269 & 15 & 15 & 254 & 94.42\% \\
P4 & 1006 & 1 & 447 & 15 & 15 & 432 & 96.64\% \\
P5 & 1006 & 2 & 324 & 15 & 15 & 309 & 95.37\% \\
P6 & 1006 & 3 & 243 & 15 & 15 & 228 & 93.83\% \\
\midrule
Total & -- & -- & 2,235 & 90 & 90 & 2,145 & 95.97\% \\
\bottomrule
\end{tabular}
\end{table}

\subsection{Malicious Injection and Trust-Window Exposure Evaluation}
As noted in Section~\ref{sec:limitations}, an active auto-approval window can be abused if a malicious process runs under the same UID before the window expires. To measure this security-usability tradeoff in practice, we wrote a 1-hour evaluation script that injects randomized attacks across three threat classes while a legitimate user accesses a protected file at different activity levels.

\subsubsection{\textbf{Methodology and Setup}}
The evaluation runs for $T=3600\text{ s}$ (1~hour) on our modified Linux 6.1 LTS kernel with $T_0=30\text{ s}$, $T_{max}=600\text{ s}$, $D_{max}=900\text{ s}$, and $m=n=3$. Before starting, the script creates two temporary unprivileged users (a legitimate user and an attacker user, both Role $R_4$), places a file containing secret information into \path{/etc/security/f_list.txt} (Domain $D_4$) and does a hard reset so all kernel tables and trust states start clean. Every request calls \texttt{open()}, tries to read the secret file and logs the returned \texttt{errno} and whether the secret information was leaked.

The legitimate user runs continuously across three equal 20-minute parts with exponentially distributed inter-arrival times to vary how often \AutoApp{} windows stay active: \textbf{High Activity} (mean 2.0~s, bounded 0.5--6.0~s), \textbf{Moderate Activity} (mean 25.0~s, 8.0--60.0~s), and \textbf{Infrequent Activity} (mean 180.0~s, 90.0--270.0~s). At the same time, three background processes inject randomized malicious open attempts using exponential gaps:

\begin{itemize}
    \item \textbf{Same-UID:} Runs as the legitimate user ($R_4$) with a mean gap of 110~s (40--220~s). This tests whether an attacker sharing the same UID can slip through an active \AutoApp{} window versus getting caught when the pair is in \Neutral{}.
    \item \textbf{Cross-UID ($R_4$):} Runs as the separate unprivileged attacker account ($R_4$) with a mean gap of 150~s (45--260~s) to verify per-pair isolation and \AutoDeny{} blocking.
    \item \textbf{Cross-Role ($R_2$):} Runs as \texttt{www-data} ($R_2$) with a mean gap of 150~s (45--260~s) to check that disallowed matrix entries ($R_2 \to D_4$) are blocked immediately with no prompts.
\end{itemize}

Since \path{/proc/file_open_approval} currently only shows the File ID, UID, inode and device numbers (and not the process name or PID), our evaluation script tells the simulated admin which requests are Same-UID attacks when they arrive in \Neutral{}. This models a real admin who can check with the user or spot an unexpected request outside of \texttt{/proc}.

\begin{figure*}[t]
    \centering
    \includegraphics[width=\textwidth]{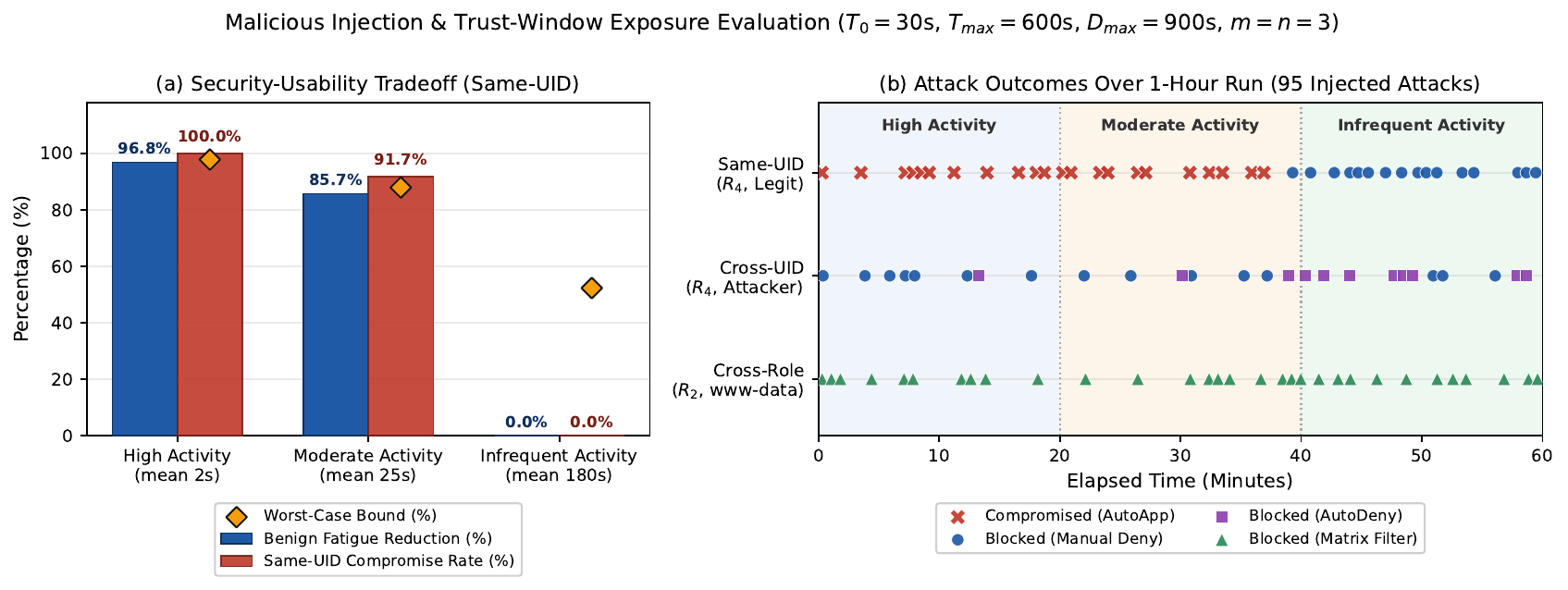}
    \caption{1-hour malicious injection and trust-window exposure evaluation ($T_0 = 30\text{ s}$, $T_{max} = 600\text{ s}$, $D_{max} = 900\text{ s}$, $m = n = 3$). (a) Security-usability tradeoff comparing benign fatigue reduction against empirical Same-UID compromise rates and theoretical worst-case bounds across the three activity regimes. (b) Timeline of all $95$ injected attacks across the three threat classes.}
    \label{fig:malicious_eval}
\end{figure*}

A background responder simulates the admin by checking \path{/proc/file_open_approval} every 0.1~s. It approves normal harmless requests (1.0--4.0~s think delay), denies all Cross-UID attacker prompts (0.5--2.0~s delay) and catches Same-UID attacks arriving in \Neutral{} with a configurable detection rate (set to $100\%$ by default, 0.5--2.0~s delay). The script records each attack outcome and compares the empirical Same-UID compromise rate against benign fatigue reduction and the worst-case exposure bound across all three parts.

\subsubsection{\textbf{Empirical Findings}}
Across the 1-hour run, the script injected $95$ malicious open attempts alongside $618$ harmless opens from the legitimate user. As shown in Table~\ref{tab:mal_threat_class}, both cross-account threats had a $0.00\%$ compromise rate. All $31$ cross role attacks was blocked immediately by the Role-Domain pre-filter with zero admin prompts and all $26$ cross UID attacks were blocked ($15$ by manual denials and $11$ by scaling \AutoDeny{} windows). For same UID compromise, $22$ of the $38$ injected attacks ($57.89\%$) succeeded in reading the secret file. All $22$ compromises happened because the attack landed inside an active \AutoApp{} window and the remaining $16$ attacks arrived in \Neutral{} and was caught manually by the admin. This is shown in Figure~\ref{fig:malicious_eval}.

\begin{table}[h]
\centering
\caption{Compromise rate by threat class over the 1-hour evaluation ($T_0 = 30\text{ s}$, $T_{max} = 600\text{ s}$, $m = n = 3$).}
\label{tab:mal_threat_class}
\footnotesize
\begin{tabular}{lrrrl}
\toprule
\textbf{Attack Class} & \textbf{Inj.} & \textbf{Comp.} & \textbf{Rate} \\
\midrule
Same-UID ($R_4$) & 38 & 22 & 57.89\% \\
Cross-UID ($R_4$) & 26 & 0 & 0.00\% \\
Cross-Role ($R_2$) & 31 & 0 & 0.00\% \\
\bottomrule
\end{tabular}
\end{table}

Table~\ref{tab:mal_tradeoff} shows the security-usability tradeoff for Same-UID attacks across the three benign activity parts. During High and Moderate Activity, the legitimate user stayed in active \AutoApp{} windows most of the time and gave fatigue reductions of $96.79\%$ and $85.71\%$. The tradeoff is that almost every Same-UID attack in these two regimes slipped through ($100.00\%$ and $91.67\%$), which came out slightly higher than the steady-state worst-case bounds ($97.80\%$ and $87.91\%$) because of the small number of injected attacks ($11$ and $12$) which landed during open windows. In contrast, under Infrequent Activity, the pair did not open the file often enough to build up trust windows ($0.00\%$ fatigue reduction), so all $15$ Same-UID attacks arrived in \Neutral{} and were blocked ($0.00\%$ compromise rate). This is much lower than the $52.29\%$ theoretical bound because every time the admin catches a Same-UID attack in \Neutral{}, it resets $j \leftarrow 0$ (returning the next window to $T_0$) and keeps future exposure windows small.

\begin{table}[h]
\centering
\caption{Security-usability tradeoff for Same-UID attacks across benign activity regimes.}
\label{tab:mal_tradeoff}
\small
\setlength{\tabcolsep}{4pt}
\begin{tabular}{l rr rrr}
\toprule
& \multicolumn{2}{c}{\textbf{Benign user}} & \multicolumn{3}{c}{\textbf{Same-UID attacks}} \\
\cmidrule(lr){2-3} \cmidrule(lr){4-6}
\textbf{Activity} & \textbf{Reqs} & \textbf{Fatigue Red.} & \textbf{Inj.} & \textbf{Succ.} & \textbf{Emp. Rate} \\
\midrule
High       & 561 & 96.79\% & 11 & 11 & 100.00\% \\
Moderate   &  49 & 85.71\% & 12 & 11 &  91.67\% \\
Infrequent &   8 &  0.00\% & 15 &  0 &   0.00\% \\
\bottomrule
\end{tabular}
\end{table}

\subsection{System Call Latency Microbenchmarks} 
To evaluate the runtime overhead introduced by our reference monitor into the \path{do_sys_openat2()} path, we performed latency microbenchmarks across 2,000 file open operations under three configurations:

\begin{enumerate} 
\item \textbf{Unmodified Kernel:} Standard unmodified Linux 6.1 LTS kernel. 
\item \textbf{Unprotected Path with modified kernel:} Modified kernel intercepting an unprotected file open (measuring the $O(1)$ hash table lookup miss cost). 
\item \textbf{Protected Path with modified kernel:} Modified kernel intercepting a protected file open. 
\end{enumerate} 

\begin{table}[h] 
\centering
\small
\caption{Latency measurements ($\text{ms}$) for 2,000 file opens} 
\label{tab:microbenchmark_results} 
\begin{tabular}{lrrrrrr} 
\toprule 
\textbf{Configuration} & \textbf{Min} & \textbf{Median} & \textbf{Mean} \\
\midrule 
Unmodified Kernel & 0.0008 & 0.0009 & 0.0014 \\ 
Unprotected Path & 0.0009 & 0.0010 & 0.0014 \\ 
Protected Path & 0.0085 & 0.1242 & 0.2390 \\ 
\bottomrule 
\end{tabular} 
\end{table} 

As shown in Table~\ref{tab:microbenchmark_results}, the unprotected path shows a median latency of $0.0010\,\text{ms}$ ($1.0\,\mu\text{s}$) compared to the unmodified kernel ($0.9\,\mu\text{s}$). This confirms that our in-kernel $O(1)$ hash table check adds negligible overhead to standard system operations.
For protected files, the median latency increases to 0.1242 ms (124.2 $\mu\text{s}$), with a minimum of 0.0085 ms (8.5 $\mu\text{s}$) and a mean of 0.2390 ms (239.0 $\mu\text{s}$). This extra time comes from the additional work performed after a hash table match: checking the (user, file) trust state machine, querying the Role-Domain access matrix, and acquiring spinlocks to safely read or update state and wait-queue structures. All of this still remains in the acceptable range of file open latency.

\section{Limitations}\label{sec:limitations}
\begin{itemize}[leftmargin=*, itemindent=0pt]
    \item \textbf{Kernel patch limitations: }This prototype currently relies on patching the linux kernel and while it simplifies initial prototype verification, it requires recompilation of the kernel in order to use it. This also makes it less practical for production environments compared to a Loadable Kernel Module (LKM) or Linux Security Module (LSM).

    \item \textbf{No protection against root: } The model does not take care of the case where the attacker has root access. A fully compromised root account can bypass the mechanism by tampering with the userspace daemon or the in-memory kernel hash tables directly.

    \item \textbf{Static Kernel Parameters: }Values such as $T_\mathrm{0}$, $w$, $m$ are hard coded in the kernel code and changing it would require changing the source code.

    \item \textbf{No difference for infrequent access: } As established in Remark~\ref{rem:boundary}, for infrequent file access requests,  auto-approval windows expire before $m$ consecutive benign requests can accumulate. The system degrades to standard manual admin approval without saving admin effort.

    \item \textbf{Trust Window Exploitation: }A malicious process could intentionally execute $m$ innocent open requests and earn an auto approval window and then carry out unauthorized reads or destructive modifications during that window before the administrator can react.

    \item \textbf{Hard-linked files are not protected}: To prevent hard-link spoofing and avoid ambiguity in path-based domain classification, our userspace daemon skips any regular file with more than one hard link \texttt{(st\_nlink > 1)}. As a result, legitimate sensitive files that have hard links cannot be protected by our prototype. Additionally, if a hard link is created for a protected file, that file will be dropped from monitoring on the next reload.

\end{itemize}

\section{Conclusions and Future Work}
\label{sec:conclusion}
We started this work by looking for a practical middle ground. Traditional Linux file security relies on static policies that completely remove the human administrator from the loop. While efficient, this struggles with changing runtime needs. On the other hand, purely interactive monitoring systems ask the admin for every single access, which quickly leads to approval fatigue.

In this paper, we described a prototype that solves this by giving the system a memory. By hooking \path{do_sys_openat2()}, our reference monitor routes file open requests through a lenient role-and-domain pre-filter and then puts the process to sleep until a human decides. But instead of asking every time, the system learns. Consecutive approvals earn a growing time window of automatic access scaled by a Geometric Progression, and consecutive denials earn a growing window of automatic refusal.

Our formal mathematical analysis and benchmarks proved that this approach actually works. We saw administrative decision fatigue drop by over 92\% in short bursts and up to 99.7\% over extended periods, all while keeping the overhead manageable with a median system call latency of 124.2 $\mu$s for protected files.

Ultimately, trust is gained and lost over time. This prototype shows that by dynamically adapting to recent access patterns, we can successfully protect highly sensitive files and keep the human in the loop without exhausting them out.

\subsubsection*{\textbf{Future Work}}\label{sec:future}
\begin{itemize}[leftmargin=*, itemindent=0pt]
    \item \textbf{Architecture Transition: } Transitioning from a kernel patch to Linux Security Module (LSM).

    \item \textbf{Dynamic Parameter Configuration: } Exposing the currently hardcoded state machine parameters ($m=3, w=2$) so that administrators can tune them dynamically at runtime

    \item \textbf{Notification UI: }Desktop notifications allowing the administrator to click \textbf{Approve} or \textbf{Deny} directly.

    \item \textbf{Interactive Administrative Dashboard: }
    \begin{itemize}
        \item Real-time pending requests in the wait queue.

        \item Live auto-approval windows and trust states per $(u, f)$ pair.

        \item Manual revocation of active auto-approval windows and administrative "pardons" to reset previously \newline penalized/distrusted pairs back to \Neutral{}.

        \item Admin authority to set a (u, f) pair to auto-approval for any time window bypassing the default mechanism.

        \item Notifications back to the user notifying them when their request is approved or disapproved.
    \end{itemize}

    \item \textbf{Context-aware dynamic thresholds: } Instead of static system-wide parameters ($m=3, w=2$), using dynamic or role-tiered learning rates based on file sensitivity (e.g., higher $m$ for /etc/shadow, lower $m$ for project directories) or user role hierarchy.

    \item \textbf{ Process Details in /proc: } Right now, \newline\path{/proc/file_open_approval} only lists the File ID, UID, inode, and device numbers, so an admin cannot see which specific program is trying to open the file. Adding details like the PID, process name, and executable path would make it much easier for the admin to tell a normal request apart from a malicious program running under the same user account.

    \item Other learning models such as linear or history sensitive etc. can be explored to suit specific needs and contexts along with its quantitative properties and guarantees.  
\end{itemize}

\bibliographystyle{ACM-Reference-Format}
\bibliography{references}

\end{document}